\documentclass[aps,prb,reprint,twocolumn,showpacs,amsmath,amssymb, amsfonts,10pt,longbibliography]{revtex4-2}
\usepackage{tikz}
\usepackage[T1]{fontenc}
\usepackage{graphicx}
\usepackage{enumitem}
\usepackage{amsmath}
\usepackage{amsfonts}
\usepackage{amssymb}
\usepackage{mwe}
\usepackage{color}
\usepackage[dvipsnames]{xcolor}
\usepackage{bm}
\usepackage{soul}
\usepackage[normalem]{ulem}

\usepackage[colorlinks,bookmarks=false,urlcolor=blue,citecolor=blue,linkcolor=blue]{hyperref}
\usepackage[capitalise]{cleveref}
\crefname{appendix}{Appendix}{Appendices}
\Crefname{appendix}{Appendix}{Appendices}

\usepackage[compat=1.1.0]{tikz-feynman}
\usepackage[compat=1.1.0]{tikz-feynhand}
\tikzset{ultra thick/.style={line width=2pt}}
\usepackage{adjustbox}
\usepackage{comment}

\newcommand{\br}{\mathbf{r}}

\newcommand{\ee}{\mathrm{e}}

\makeatletter
\let\@fltstk\@empty
\makeatother

\date{\today}

\begin{document}
\title{Vortex functional renormalization group for two-dimensional quantum gases}

\author{Xin Chen$^1$}
\email{chenx825@gmail.com}
\affiliation{$^1$Institut f\"ur Theoretische Physik, Universit\"at Heidelberg, D-69120 Heidelberg, Germany}

\begin{abstract}
We develop a unified functional renormalization group (FRG) approach that incorporates topological defects into the description of fermionic superfluids. By employing a particle-vortex duality transformation and a real-space hard-disk regulator, we derive a set of flow equations that simultaneously capture microscopic pairing fluctuations and the macroscopic Berezinskii-Kosterlitz-Thouless (BKT) physics of vortex unbinding. Applying this method to the two-dimensional BEC-BCS crossover, we map out the phase diagram and the superfluid fraction. Our results recover the BCS pairing scale and the BKT universality of the dimer gas in the respective limits. Throughout the crossover, the pairing instability sets the scale and the BKT class is the universality class. The method also gives a consistent description of the strongly correlated crossover region, where the critical temperature exhibits a maximum.
\end{abstract}

\maketitle

\section{\label{sec:intro}Introduction}

In two-dimensional (2D) quantum systems, strong quantum fluctuations lead to the breakdown of the conventional Ginzburg-Landau paradigm at any finite temperature. According to the Mermin-Wagner-Hohenberg theorem, continuous symmetries of systems with sufficiently short-range interactions cannot be spontaneously broken in two dimensions at finite temperature, owing to the infrared divergence of long-wavelength thermal fluctuations~\cite{mermin1966, hohenberg1967}. A 2D superfluid therefore develops quasi-long-range order, an algebraic decay of spatial correlations terminated by the Berezinskii-Kosterlitz-Thouless (BKT) transition~\cite{Berezinskii1971, Kosterlitz1973}. Measurements of the first-order correlation function $g_1(r)$ confirmed algebraic coherence decay and a universal critical exponent across the crossover~\cite{Hadzibabic2006, Ries2015, Murthy2015}. Sound and thermodynamic probes revealed the universal jump in superfluid density at the BKT transition~\cite{Christodoulou2021} and mapped the finite-temperature equation of state~\cite{Bohlen2020}. Quantized vortices have now been created and imaged in a homogeneous 2D Fermi superfluid across the crossover, their number growing with temperature as expected for thermal activation of BKT vortex pairs~\cite{Mkrtchyan2026arXiv}. The interplay between the BKT transition and the continuous crossover from Bardeen-Cooper-Schrieffer (BCS) to Bose-Einstein condensation (BEC) remains a central challenge for 2D fermionic systems~\cite{Bloch2008, Hadzibabic2011}.

The mean-field Bogoliubov-de Gennes (BdG) formalism~\cite{deGennes1966} describes the (zero-temperature) ground state of the 2D BEC-BCS crossover and the smooth evolution of the pairing gap and the fermionic chemical potential~\cite{Miyake1983, Randeria1989}. At finite temperatures, however, BdG theory fails qualitatively in two dimensions. It predicts a conventional second-order phase transition with true long-range order, in violation of the Mermin-Wagner-Hohenberg theorem. The missing ingredient is pairing fluctuations beyond the saddle point. Nozi\`eres and Schmitt-Rink~\cite{Nozieres1985} incorporated normal-state Gaussian pairing fluctuations and showed that they yield a continuous crossover from BCS to BEC in three dimensions. Since Randeria et al.~\cite{Randeria1989,Randeria1990}, this approach has been extended to two dimensions~\cite{Bertaina2011, He2015, Salasnich2015, Bighin2016, Bighin2016prb, Salasnich2017, Zhou_2023}, where the fluctuations remove this spurious long-range order. These fluctuation-corrected approaches describe the pairing fluctuations in terms of a complex bosonic pair field and renormalize the superfluid density. They yield estimates for the transition temperature but fail to capture the underlying nature of the BKT transition. The hydrodynamic formalism of Popov offers a complementary route, targeting the low-energy effective action of the phase and amplitude of this pair field~\cite{Popov1972, Popov1987}. These methods treat singular topological defects and microscopic fermionic excitations in separate frameworks, motivating BKT approaches based on the functional renormalization group (FRG)~\cite{Wetterich1993, Diehl2010, Isaule2020, Faigle2021, Dupuis2021}. The FRG has determined the equation of state and the superfluid transition temperature across the BCS-BEC crossover, including the crossover from three to two dimensions~\cite{Boettcher2012, Faigle2021}, but in these truncations the transition temperature is the scale where the pairing gap closes and the vortex physics of the two-dimensional transition is not resolved.

The BKT transition is most naturally formulated in terms of the Coulomb gas model or the sine-Gordon model, which govern the statistical mechanics of the vortices and the phase field dual to the superfluid phase~\cite{Minnhagen1987}. In these effective field theories, the transition is driven by the unbinding of vortex-antivortex pairs when the superfluid stiffness falls below a universal critical value~\cite{Nelson1977PRL}. Renormalization group analyses of the sine-Gordon model and equivalent Coulomb gas~\cite{Kosterlitz1974, Jose1977PRB}, and FRG studies with tailored regulators or duality transformations~\cite{Nagy2009, Jakubczyk2014, Defenu2017, DavietDupuis2019}, recover the universal BKT scaling laws. These studies, however, typically take the sine-Gordon model as their starting point, rather than deriving it from the microscopic fermionic Hamiltonian that underlies the BEC-BCS crossover.

To our knowledge, no framework combines the strong quantum fluctuations of the BEC-BCS crossover with an explicit treatment of vortex defects. Hydrodynamic approaches couple density and phase but typically neglect singular vortex configurations~\cite{Isaule2018}, whereas sine-Gordon treatments retain only the phase, with the stiffness fixed as an ultraviolet input~\cite{Nagy2009, DavietDupuis2019}. That approximation is inadequate for the BEC-BCS crossover, where large density fluctuations dominate the quantum corrections to the effective action. As a result, $T_c$ across the crossover has often been obtained by patching fermionic theories, which omit vortices, onto bosonic theories, which lack the microscopic density dynamics~\cite{Bighin2016prb, Bighin2017SciRep, Mulkerin2017PRA}. Resolving the competition between pair formation and phase coherence therefore requires a single, unified renormalization group flow that bridges microscopic density and pair fluctuations, and the macroscopic topological defects.

\begin{figure}[t]
    \centering
    \includegraphics[width=0.49\textwidth]{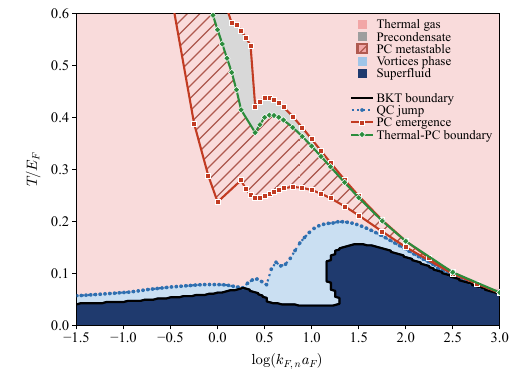}
    \caption{Phase diagram of the BEC-BCS crossover at fixed total density $n_\text{tot}=k_{F,n}^2/(2\pi)$, with $E_F=k_{F,n}^2/(2m_F)$, in the plane of $T/E_F$ and $\log(k_{F,n} a_F)$, from the vFRG flow. Shaded regions: thermal gas, precondensate (PC), metastable PC (hatched), vortices phase, and superfluid. Boundaries: BKT boundary (black solid); quasi-condensate (QC) onset, the QC jump (blue dotted, circles), across which the quasi-condensate density jumps from zero to a finite value; PC emergence (red solid, squares); thermal-PC boundary, the Maxwell line $T_M$ (green solid, diamonds).}
    \label{fig:scaleVsTc}
\end{figure}

In this work, we introduce the vortex functional renormalization group (vFRG), a unified formalism treating fermions, composite bosons, and vortices on an equal footing. Via a particle-vortex duality transformation, we map the phase fluctuations of the Popov action onto a dual sine-Gordon theory with vortices as explicit dynamical degrees of freedom. We introduce a real-space hard-disk regulator and exploit an operator product expansion (OPE) to derive closed flow equations for the superfluid stiffness and vortex fugacity. This approach yields the phase diagram and superfluid fraction across the 2D BEC-BCS crossover from a single renormalization group flow. The same flow shows the order parameter decaying algebraically with the infrared scale, $|\langle d\rangle|\propto k^{mT/(4\pi\rho_s)}$ with the superfluid density $\rho_s$. Since the exponent is positive at any temperature $T>0$, $|\langle d\rangle|\to0$ as $k\to0$, reproducing the Mermin-Wagner theorem within a single flow. We recover the standard BKT universality in the bosonic limit and the BCS pairing scale in the fermionic limit. The pairing instability sets the scale, and the BKT class is the universality class. We further obtain a consistent description of the strongly correlated intermediate regime where the critical temperature attains a maximum. \cref{sec:anszt} introduces the framework and the duality transformation, \cref{sec:vfrg} and \cref{sec:RigidBall} the vFRG ansatz and the hard-disk regulator, \cref{sec:BCS} the application to the attractive Fermi gas, and \cref{sec:results} the phase diagrams and flow trajectories.

\Cref{fig:scaleVsTc} shows the phase diagram at fixed total density $n_\text{tot}$, with $E_F=k_{F,n}^2/(2m_F)$ and $k_{F,n}=\sqrt{2\pi n_\text{tot}}$. A dimer is a bound pair of one spin-up and one spin-down fermion, molecule-like on the BEC side and Cooper-pair-like on the BCS side. At high temperature the gas is thermal and normal. The precondensate (PC) lies inside the PC-emergence region: there the thermal flow reaches the pairing instability at its end, but dimer-dimer scattering raises the dimer energy and suppresses the quasi-condensate density to zero. The flow thus meets the Thouless criterion at a finite scale without a condensate surviving to $k=0$, the structure that the FRG literature calls precondensation~\cite{Boettcher2012, Boettcher2014, Boettcher2015}. Here the suppression is by the dimer-dimer interaction, rather than by long-wavelength fluctuations of the pair field~\cite{Diehl2010}. The thermal-PC boundary, the Maxwell line $T_M$, separates the stable precondensate from a metastable branch (hatched), in which the thermal gas is the equilibrium phase. Below the quasi-condensate onset the quasi-condensate density is finite, but the stiffness $\rho_s$ is too low to bind vortices: this is the vortices phase, not a superfluid. Below the BKT boundary the vortices are bound and the phase is superfluid. The thermal gas, the precondensate, and the vortices phase are all normal (non-superfluid) phases, but the vortices phase can have a finite quasi-condensate density.

The BKT boundary in \cref{fig:scaleVsTc} reaches its local maximum $T_c/E_F\approx0.07$ at $\log(k_{F,n}a_F)=0.27$, about a factor of two below the largest measured value, $T_c/E_F\approx0.16$~\cite{Murthy2015}. On the BCS side the boundary is not single-valued beyond $\log(k_{F,n}a_F)\approx1$, and its upper edge reaches $T_c/E_F\approx0.15$, of the order of the measured value. The difference from other predictions may be physical rather than a truncation artifact. Two effects compete: the Fermi sea reduces the density of condensed Cooper pairs and thereby the superfluid density, while the pair dispersion curvature increases (the effective pair mass decreases), enhancing the stiffness. The latter dominates and raises the transition temperature. Improving the truncation of the flow can also shift these values, so the precise value of $T_c$ across the crossover can be refined.

\section{\label{sec:anszt}Theoretical framework}

We begin by considering a two-dimensional Bose-Einstein condensate of bosons with mass $m$ interacting via an s-wave contact potential of strength $g$. The system is described by the microscopic action:
\begin{eqnarray}
    S = \int dx~\left[\psi^\dagger \left(\partial_\tau-\mu-\frac{\nabla^2}{2m}\right)\psi + \frac{g}{2} |\psi|^4\right],\label{eq:oriAct}
\end{eqnarray}
where $\psi(x)$ is the complex bosonic field at the spacetime coordinate $x = ({\mathbf{r}},\tau)$, and $\psi^\dagger$ denotes its complex conjugate. The integral measure is defined as $\int dx\equiv\int d^2{\mathbf{r}} \int_0^\beta d\tau$, with $\beta=1/T$ being the inverse temperature.

In two dimensions, the contact coupling \(g\) requires ultraviolet regularization. It is related to the physical 2D boson-boson scattering length $a_{2D}$ by the standard renormalization condition $1/g = -(m/2\pi)\log(a_{2D}\Lambda \ee^{\gamma}/2)$~\cite{Petrov2001,Levinsen2015}, where $\Lambda$ is the momentum cutoff. The superfluid phase is stable only for repulsive effective interactions, $g>0$, which with this convention requires $a_{2D}\Lambda<2\ee^{-\gamma}$, i.e.\ $a_{2D}\lesssim1/\Lambda$. \cref{sec:BCS} uses $a_F$ for the fermion-fermion scattering length and $g$ for the dimer-dimer coupling, the counterpart of $a_{2D}$ here.

Thermal phase fluctuations forbid true long-range order in two dimensions at any finite temperature~\cite{mermin1966, hohenberg1967}. To capture them explicitly, we adopt the Madelung representation $\psi=\sqrt{\rho}\,e^{i\theta}$. Expanding about the mean-field density yields the hydrodynamic Popov action~\cite{Popov1972, popov1973quantum,Popov1987}:
\begin{align}
S=&\int dx\Bigg[i\delta \rho\partial_{\tau}\theta + \frac{\rho}{ 2m}(\nabla \theta)^2 +\frac{(\nabla \delta\rho)^2}{ 8m\rho} + \frac{g}{ 2}(\delta \rho)^2\Bigg]. \label{eq:popovAct}
\end{align}
Here, the density is decomposed as $\rho = \rho_0+\delta \rho$, where $\rho_0=\mu/g$ is the mean-field spontaneous-symmetry-breaking (SSB) density and $\delta \rho$ describes the amplitude fluctuations. At the mean-field level $\rho_0$ would be the condensate density. In two dimensions, however, long-wavelength phase fluctuations destroy global off-diagonal long-range order, so true Bose-Einstein condensation is forbidden; $\rho_0$ then represents a quasi-condensate density, the density of particles that are locally phase-coherent, and remains finite. The perturbative loop corrections to $\rho_0$ coincide with those to the total particle density of the Bose gas~\cite{Popov1972}, so that the quasi-condensate density equals the total density in the weakly interacting limit described by the Popov action.

The full hydrodynamic action also contains $i\rho_0\partial_\tau\theta$, a total derivative in imaginary time. Its integral equals $2\pi i\,n_wN$, with $n_w$ the winding number of $\theta$ in imaginary time and $N$ the particle number. For integer $N$ the term contributes a factor $\ee^{2\pi i n_wN}=1$ and drops out of the equations of motion.

The Popov action offers a convenient way of canceling infrared (IR) divergences. It has, however, drawbacks that limit its use in standard FRG calculations. In particular, the quantum pressure term, $(\nabla \delta \rho)^2/[8m(\rho_0+\delta \rho)]$, generates interaction vertices to all orders in $\delta \rho$ upon expansion, which complicates loop calculations. Isaule et al.~\cite{Isaule2018} addressed related challenges by introducing an interpolating representation that smoothly switches between Cartesian and amplitude-phase fields within the FRG. While their approach yields a stable superfluid phase in two dimensions, it does not account for topological vortex excitations, which are essential for describing the BKT transition. A complementary FRG approach in the amplitude-phase representation was developed by Defenu et al.~\cite{Defenu2017}, who integrated out amplitude fluctuations to obtain an effective sine-Gordon model with a renormalized stiffness. Their sequential treatment of amplitude and vortex fluctuations, however, relies on a scale separation that is not generally guaranteed and can compromise the ordering of the RG flow. The present vFRG framework overcomes this limitation by incorporating vortices explicitly. To this end, we introduce a particle-vortex duality transformation~\cite{XGWen1990, DungHaiLee1991, AndreasKarch2016}, which maps vortices onto fundamental fields in the dual theory.

Starting from the Popov action \cref{eq:popovAct}, we split the phase into a smooth (spin-wave) component $\theta_{w}$ and a singular vortex component $\theta_{v}$. The boson field $\psi$ possesses $U(1)$ symmetry, so the phase variable $\theta$ is a compact variable defined modulo $2\pi$.

\begin{equation}
    \theta(\mathbf{r},\tau) = \theta_{w}(\mathbf{r},\tau) + \theta_{v}(\mathbf{r},\tau).
\end{equation}

For a set of vortices located at positions $\mathbf{r}_i(\tau) = (r_{i,x}(\tau), r_{i,y}(\tau))$ with winding numbers $n_i$, the singular component reads

\begin{equation}
    \theta_{v}({\mathbf{r}},\tau) = \sum_i n_{i}\arctan\left( \frac{r_y-r_{i,y}(\tau)}{r_x-r_{i,x}(\tau)} \right).
\end{equation}

We introduce an auxiliary current field $\mathbf{J}=(J_x, J_y)$ to linearize the kinetic term. The action reads
\begin{align}
    S = \int dx~ \bigg[ &i\delta \rho \partial_{\tau}\theta +i\mathbf{J}\cdot\nabla \theta + \frac{m}{2} \frac{\mathbf{J}^2}{\rho_0+\delta \rho} \nonumber \\
    &+ \frac{1}{8m(\rho_{0} + \delta \rho)}(\nabla \delta\rho)^2 +\frac{g}{2}(\delta \rho)^2 \bigg].\label{eq:rhoJact}
\end{align}
Integrating out the smooth component $\theta_{w}$ yields the continuity equation as a constraint.

\begin{equation}
    \partial_{\tau}\delta \rho + \nabla \cdot\mathbf{J} = 0.\label{eq:consrvLaw}
\end{equation}

The general solution to this constraint can be expressed in terms of a dual scalar field $\phi$ and a gauge field $\mathbf{a}=(a_x,a_y)$ (Helmholtz decomposition)~\cite{popov1973quantum}.
\begin{align}
\left\{\begin{aligned}
    \delta \rho &= \partial_{x}a_{y} - \partial_{y} a_{x} \equiv \nabla \times \mathbf{a}, \\
     J_{x} &= \partial_{y}\phi - \partial_{\tau}a_{y}, \\
    J_{y} &= \partial_{\tau}a_{x} - \partial_{x}\phi.
    \end{aligned}\right.\label{eq:Helmholtz}
\end{align}
The change of variables in the path-integral measure and the Coulomb gauge condition are given in \cref{app:appendBVD}.

Substituting these expressions back into the action gives
\begin{align}
    S \approx& \int dx ~\bigg[ i \phi \nabla \times \nabla \theta_{v} + \frac{(\nabla \delta \rho)^2}{8m(\rho_0+\delta\rho)} + \frac{g}{2}(\delta \rho)^2 \nonumber \\
    &+ \frac{m}{2(\rho_{0}+\delta \rho)} \left( (\nabla \phi)^2 + (\partial_\tau \mathbf{a})^2 - 2\nabla\phi \cdot \partial_{\tau} \mathbf{a} \right) \nonumber  \bigg]\nonumber \\
    =& S_q[\phi,\delta \rho] + \sum_{\{\br_i\}}2\pi \beta i\phi(\br_i).\label{eq:staticVorAct}
\end{align}
\cref{eq:staticVorAct} holds in the static vortex approximation ($\dot{\br}_i\approx0$), where $\br_i(\tau)\approx \br_i(0)\equiv \br_i$. The term $i\rho_0\partial_\tau\theta$ of the full hydrodynamic action is omitted here for the reason given after \cref{eq:popovAct}.

Integrating over vortex configurations and summing over winding numbers $n_i$ leads to the effective sine-Gordon action.
\begin{align}
    Z &= \int \mathcal{D}\phi \mathcal{D}\rho ~ \prod_{i} \left( 1 + \sum_{n_{i}} e^{-2\pi i\beta n_{i} \phi(\vec{x}_{i})} \right) e^{-S_{q}} \nonumber \\
    &\approx \int \mathcal{D}\phi \mathcal{D}\rho \exp \left[ -S_{q} + \int d^2\br ~ 2y \cos(2\pi\beta \phi(\br)) \right].\label{eq:SineGordonAct}
\end{align}
The parameter $y$ denotes the vortex fugacity for $n_i=\pm1$, with its bare value fixed in \cref{app:appendBVD}.

We apply a Hubbard-Stratonovich transformation to the quantum action $S_q[\phi,\delta\rho]$ to cast the interaction vertices into the form of a Yukawa coupling.
\begin{align}
S_q &= \int dx~ \Bigg[\frac{\rho}{2m}\mathbf{l}^2 + i\mathbf{l}\cdot \left(\nabla\phi+\partial_\tau \frac{\varepsilon\cdot \nabla}{\nabla^2} \delta \rho\right) \nonumber\\
&\quad +2m\rho\mathbf{v}^2 + i\mathbf{v}\cdot \nabla\delta \rho +\frac{g}{2}(\delta \rho)^2 \Bigg], \label{eq:qAct}
\end{align}
where the auxiliary vector fields $\mathbf{l}=(l_x,l_y)$ and $\mathbf{v}=(v_x,v_y)$ originate from the decomposition of the action in \cref{eq:staticVorAct}, and $\varepsilon$ is the antisymmetric tensor, $\varepsilon^{x,y}=-\varepsilon^{y,x}=1$. The matrix form of the quadratic action is given in \cref{app:appendBVD}.

\section{\label{sec:vfrg}Vortex FRG ansatz}

To derive the flow equations systematically, we use the FRG formalism~\cite{Wetterich1993, Dupuis2021}. The central object is the scale-dependent effective average action $\Gamma_k$, which interpolates smoothly between the microscopic action at the ultraviolet (UV) cutoff $k=\Lambda$ and the full quantum effective action in the IR limit $k \to 0$. To implement this interpolation, an infrared regulator is introduced which suppresses fluctuations with momenta below a running scale $k$. Its evolution is governed by the Wetterich equation~\cite{Wetterich1993}:
\begin{align}
k\partial_k \Gamma_k = \frac{1}{2} k\tilde{\partial}_k\text{Tr} \left[ \log\left( \Gamma_k^{(2)} + R_k \right) \right],\label{eq:wetterich}
\end{align}
where $\Gamma_k^{(2)}=\delta ^2 \Gamma_k/(\delta \Psi(-k)\delta\Psi(k))$ denotes the second functional derivative of $\Gamma_k$ with respect to the field basis $\Psi = \left(\phi,l_x,l_y,\delta \rho,v_x,v_y\right)^T$, whose components are defined after \cref{eq:qAct}. $R_k$ is the IR regulator matrix, and the partial derivative $\tilde{\partial}_k$ acts only on the regulator $R_k$. For simplicity, we adopt a sharp Wilsonian IR regulator acting solely in momentum space:
\begin{align}
    G_k(\mathbf{p}) = &(\Gamma^{(2)}_k(\mathbf{p}) [\Psi=0]+ R_k(\mathbf{p}))^{-1}\nonumber\\
    =& (\Gamma_k^{(2)}(\mathbf{p}))^{-1}[\Psi=0]\theta(|\mathbf{p}|-k).
\end{align}
The regulator enters through the two-point function at the homogeneous background $\Psi=0$, so that it depends only on momentum, not on the fields.

To solve the Wetterich equation, we propose the following truncation of the scale-dependent effective action, which we call the vFRG ansatz:
\begin{align}
    \Gamma_k =& \int dx\Bigg[\frac{A_{l,k}\rho}{2m}\mathbf{l}^2 + i\mathbf{l}\cdot \left(\nabla\phi+\partial_\tau \frac{\varepsilon\cdot \nabla}{\nabla^2} \delta \rho\right) \nonumber\\
& +2mA_{v,k}\rho\mathbf{v}^2 + i\mathbf{v}\cdot \nabla\delta \rho +\frac{g_k}{2}(\rho-\rho_{0,k})^2 \nonumber\\
&+\frac{1}{2}\Psi^\dagger R_k \Psi \Bigg] +\int d^2\br~2y_k\cos(2\pi \beta\phi(\br)). \label{eq:Gammak}
\end{align}
where $\phi$ is the dual field and $\mathbf{l}$, $\mathbf{v}$ are the auxiliary fields of \cref{sec:anszt}. The duality transformation is exact in the presence of a condensate and applies in 2+1 dimensions. The vFRG ansatz \cref{eq:Gammak} takes \cref{eq:qAct} as its ultraviolet limit and adds the scale-dependent renormalizations $A_{l,k}$ and $A_{v,k}$.

The dispersion relation for density fluctuations follows from the poles of the inverse propagator $\Gamma_k^{(2)}[\Psi=0]$, yielding $E_{\mathbf{p}}=\sqrt{(A_{l,k}/A_{v,k})\epsilon_{\mathbf{p}}(\epsilon_{\mathbf{p}}+2 g_k A_{v,k}\rho_{0,k})}$, where $\epsilon_\mathbf{p} = \mathbf{p}^2/(2m)$ is the free-particle dispersion. At low momenta, $E_{\mathbf{p}}$ reduces to a linear phonon dispersion $E_{\mathbf{p}} \simeq c |\mathbf{p}|$ with sound velocity $c=\sqrt{A_{l,k}g\rho_{0,k}/m}$. This takes the hydrodynamic form $c=\sqrt{\rho_s/(m\kappa)}$ with superfluid density $\rho_s=A_{l,k}\rho_{0,k}$ and compressibility $\kappa=\partial\rho_{0,k}/\partial\mu=1/g_k$, so $A_{l,k}=\rho_s/\rho_{0,k}$ is the superfluid density fraction. At higher momenta, the dispersion crosses over from linear to quadratic behavior. The momentum scale of this crossover defines the healing length
\begin{equation}
    \xi = (2m A_{v,k} g \rho_{0,k})^{-1/2},
    \label{eq:heal}
\end{equation}
which sets the radius of the vortex cores. The coupling $A_{v,k}$ renormalizes the dispersion of the density mode and thereby the healing length. Both $A_{l,k}$ and $A_{v,k}$ enter the vFRG ansatz as flowing parameters.

By taking the first and second functional derivatives of the Wetterich equation (\cref{eq:wetterich}), we derive the flow equations for the couplings $A_{l,k}$, $A_{v,k}$, $\rho_{0,k}$, and $g_k$:
\begin{subequations}\label{eq:flowBEC}
\begin{align}
&k\frac {d}{dk}\rho_{0,k}=  \frac{mA_{l,k}\epsilon^2_k}{2\pi E_k}(1+2n_B)-\frac{m\epsilon_k}{2\pi}\sqrt{A_{l,k}A_{v,k}},\label{eq:drho}\\
&k\frac {d}{dk} g_k=\frac{mg_k^2A_{l,k}^2\epsilon_k^3}{2\pi E_k^3}\Big(-2\beta\partial_\beta n_B +1+2n_B\Big),\label{eq:dg}\\
&k\frac {d}{dk}A_{l,k}=\frac{mA_{l,k}^2\beta\epsilon_k^2}{\pi\rho_{0,k}}n_B(1+n_B),\label{eq:dAl}\\
&k\frac {d}{dk}\log(A_{v,k})=-2k\frac{d}{dk}\log(\rho_{0,k}),\label{eq:dAv}
\end{align}
\end{subequations}
where $n_B = 1/(\exp({\beta {E_k}})-1)$ denotes the Bose-Einstein distribution. The quantities $\epsilon_k$ and $E_k$ correspond to the free-particle dispersion $\epsilon_\mathbf{p}$ and the quasiparticle dispersion $E_\mathbf{p}$, respectively, evaluated at the momentum scale $|\mathbf{p}|=k$. In the limit $A_{l,k}=A_{v,k}=1$, \cref{eq:drho} reduces to the standard mean-field results~\cite{Schick1971,FisherHohenberg1988}. The second term of \cref{eq:drho} is a vacuum subtraction fixed by the free-gas limit $g_k\to 0$ at $T=0$; \Cref{app:vacsub} derives it and shows that \cref{eq:dAv} inherits the same subtraction. \Cref{app:mfBKT} shows how the FRG cancels the logarithmic infrared divergence that the mean-field quasi-condensate density and the thermal depletion each carry in two dimensions. The cancellation reproduces the infrared behavior obtained for the quasi-condensate density in Refs.~\cite{Dupuis2009PRL,Dupuis2009PRA}. The first-order correction to $A_{l,k}$ from \cref{eq:dAl} in this limit reproduces the mean-field expression for the depletion, $\rho_s/\rho-1$, so that $A_{l,k}$ indeed represents the ratio $\rho_{s,k}/\rho_{0,k}$. In the weakly interacting limit the quasi-condensate density equals the total density, and this ratio coincides with $\rho_s/\rho$. This relation is not imposed by an additional physical requirement such as a scale-independent healing length. Rather, it follows from the one-loop structure of the flow equation within the present truncation. At $T=0$ the source term of \cref{eq:dAl} vanishes, so $A_{l,k}$ stays at its ultraviolet value $A_{l,\Lambda}=1$ and $\rho_s=\rho_{0,k}$. In the dilute bosonic limit this is the value required by Galilean invariance.

The ansatz of $\psi=\sqrt{\rho}\exp(i\theta)$
yields the following expressions for the normal and anomalous single-boson propagators in the limit $A_{l,k}\rho_{0,k}\gg mT$:
\begin{subequations}
    \begin{align}
&G_\psi(\mathbf{p}, z)=\frac{z + g \rho_{0,k} +\frac{A_{l,k}+A_{v,k}^{-1}}{2}\epsilon_\mathbf{p}}{z^2-\Big(\frac{A_{l,k}}{A_{v,k}}\Big)\epsilon_\mathbf{p}(\epsilon_\mathbf{p}+2gA_{v,k}\rho_{0,k})},\label{eq:Gpsi}\\
&G^A_\psi(\mathbf{p},z) = \frac{-g\rho_{0,k}-\frac{A_{v,k}^{-1}-A_{l,k}}{2}\epsilon_\mathbf{p}}{z^2-\Big(\frac{A_{l,k}}{A_{v,k}}\Big)\epsilon_\mathbf{p}(\epsilon_\mathbf{p}+2gA_{v,k}\rho_{0,k})}.\label{eq:GpsiA}
\end{align}
\end{subequations}
The condition $A_{l,k}\rho_{0,k}\gg mT$ corresponds to the vortex-confinement regime, where the superfluid stiffness dominates over thermal fluctuations and vortex-antivortex pairs remain bound. 
In \cref{app:singleBoson} we provide a more rigorous discussion of the single-boson propagators.

\section{\label{sec:RigidBall}Real space Wetterich equation}

The field components $\Psi$ in the vFRG ansatz fall into two classes: the static (frequency-independent) field $\phi$ and the dynamical (frequency-dependent) fields $\mathbf{l}$, $\mathbf{v}$, and $\delta\rho$. This split is a truncation. In the static-vortex approximation of \cref{sec:anszt} the vortex term carries no $\tau$ dependence, so $\phi$ is kept in its zero Matsubara mode, while $\mathbf{l}$, $\mathbf{v}$, and $\delta\rho$ carry the quantum sector. Accordingly, the action \cref{eq:Gammak} splits into a thermal sector and a quantum sector. The Green's function of $\phi$, $-\langle\phi(-\mathbf{p})\phi(\mathbf{p})\rangle = {A_{l,k}\rho_{0,k}}/({m\beta\mathbf{p}^2})$, couples to the quantum sector through the stiffness $A_{l,k}\rho_{0,k}$.

In the sine-Gordon model the cosine term $\cos(2\pi\beta\phi)$ creates and annihilates vortices and therefore governs the BKT transition. The vortex fugacity $y_k$ renormalizes the superfluid stiffness $A_{l,k}\rho_{0,k}$ along the flow. We therefore need a framework that incorporates these vortex-induced corrections into the renormalization of $A_{l,k}$.

The thermal sector of \cref{eq:Gammak} reads
\begin{align}
    S^T_k=\int d^2\br\Bigg[{\frac{mT}{2(2\pi)^2A_{l,k}\rho_{0,k}}}(\nabla\tilde{\phi})^2 + 2 y_k\cos(\tilde{ \phi})\Bigg],\label{eq:SkT}
\end{align}
where $\tilde{\phi}=2\pi\beta\phi$. In the sine-Gordon model, the product of the operators $\exp(i\tilde{\phi})$ and $\exp(-i\tilde{\phi})$, contracted with Wick's theorem, reduces to a linear combination of $(\nabla\tilde{\phi})^2$ and vertex operators $\exp(in\tilde{\phi})$ with $n\in \mathbb{Z} \setminus \{0\}$. This contraction is the operator product expansion. To exploit the structure of the OPE, we propose a modified Wetterich equation that explicitly accounts for these operator products.

The composite operators $\exp(\pm i\tilde{\phi})$ are denoted ${O}_\alpha$~\cite{Floerchinger2009}. We introduce sources $J$ for the field $\tilde{\phi}$ and sources $\epsilon_\alpha$ for the composite operators $O_\alpha$. The connected generating functional $W_k$ is defined as:
\begin{align}
    W_k[J,\epsilon]=\log\bigg[\int {\cal D}\tilde{\phi}\exp\Big({-S^T_k+J\tilde{\phi}+\epsilon_\alpha O_\alpha}\Big) \bigg].
\end{align}
The Legendre transformation of $W_k$ is denoted as $\Gamma_k^T[\varphi,v_\alpha]$, where $\varphi$ and $v_\alpha$ are the canonically conjugate variables of $J$ and $\epsilon_\alpha$, respectively.

With these definitions the OPE relation takes the form
\begin{subequations}
    \begin{align}
        &O_\alpha(\mathbf{x}) O_\beta(\mathbf{y}) =\sum_\gamma f^\gamma_{\alpha,\beta}(\mathbf{x}-\mathbf{y})O_\gamma\Big(\frac{\mathbf{x}+\mathbf{y}}{2}\Big),\label{eq:OPEori}\\
        &\frac{\delta^2 W_k[J,\epsilon]}{\delta_{\epsilon_\alpha}\delta_{\epsilon_\beta}}=\sum_\gamma f_{\alpha,\beta}^\gamma(\mathbf{x}-\mathbf{y})  v_\gamma\left(\frac{\mathbf{x}+\mathbf{y}}{2}\right).\label{eq:OPEwk}
    \end{align}
\end{subequations}
The modified Wetterich equation, derived in \cref{app:appRigidBall}, then reads
\begin{align}
    &k\partial_{k}\Gamma^T_{k} \nonumber \\=& { \frac{1}{2}\text{Tr}\Bigg[  k\partial_{k}R_{k} \Bigg( G_{k;\text{RS}}
     + G_{k;\text{RS}} \frac{\delta^2\Gamma^T_{k}}{\delta \varphi \delta v} \frac{\delta^2 W_{k}}{\delta\epsilon\delta\epsilon} \frac{\delta^2\Gamma^T_{k}}{ \delta v\delta \varphi} G_{k;\text{RS}} \Bigg) \Bigg]},\label{eq:RigidBallWetterich}
\end{align}
where $G_{k;\text{RS}}[\varphi,v] = (\delta^2_\varphi\Gamma^T_k[\varphi,v] + R_k)^{-1}$~\cite{Pagani2020}. Since \cref{eq:RigidBallWetterich} incorporates the OPE information of \cref{eq:OPEwk} directly, the flow equations for $\Gamma^T_k$ close. They reduce to the perturbative RG around the conformal field theory (CFT)~\cite{Zamolodchikov1991, Sonoda1992, Sonoda1993, MikhakZarkesh1994} when $\Gamma^T_k$ depends linearly on $v$, $\Gamma^T_k[\varphi,v] = \Gamma^T_{0,k}[\varphi] + \sum_\alpha v_\alpha \Gamma^T_{\alpha,k}[\varphi]$.

Analyzing the one-particle irreducible (1PI) vertices motivates the effective ansatz for $\Gamma_k^T$:
\begin{align}
    \Gamma_k^T[\varphi,v]= \int d^2\br \left[ {\frac{K_k}{2}}(\nabla \varphi)^2 + \sum_{n=\pm1} y_{n,k} v_{n} \mathrm{e}^{in\varphi} \right],
\end{align}
where $K_k = {(mT)}/{\big(4\pi^2A_{l,k}\rho_{0,k}\big)}$ and $y_{\pm1, k} = y_k$ as in \cref{eq:SkT}. Substituting this ansatz into \cref{eq:RigidBallWetterich} yields the flow equations for $K_k$ and $y_k$:
\begin{subequations}\label{eq:flowVFRG}
    \begin{align}
        &k {\frac{d}{dk}} K_k =  y_{k}^2\text{Tr}\Big[|\mathbf{x}-\mathbf{y}|^2k\partial_k G_{k;\text{RS}}^0f^0_{-1,1}\Big],\label{eq:dKk}\\
        &k{\frac{d}{dk}} y_k = {\frac{y_k}{2}}k\partial_k G_{k;\text{RS}}^0(\mathbf{x},\mathbf{x}),\label{eq:dyk}
    \end{align}
\end{subequations}
where $G_{k;\text{RS}}^0(\br) =G_{k;\text{RS}}[\varphi=0,v=0](\br)$. Motivated by the spatial locality of the OPE and the short-range nature of vortex interactions, we introduce a real-space regulator. Without the infrared regulator ($k \to 0$), the real-space Green's function takes the standard logarithmic form $G_{\text{RS}}^0(\mathbf{r}) = -(1/4\pi K) \log((|\mathbf{r}|^2+\xi^2)/\xi^2)$, where $\xi$ is the healing length. 

To construct a real-space analogue of the Wilsonian momentum cutoff, we require a regulator that suppresses correlations at distances exceeding the infrared length scale $L_k = 1/k$. Accordingly, we introduce the real-space hard-disk regulator, which explicitly truncates the logarithmic tail:
\begin{align}
G_{k;\text{RS}}^0(\br) = & -\frac{1}{4\pi K_k} \log\left( \frac{|\br|^2+\xi^2}{\xi^2} \right) \theta\left( k^{-1}-|\br| \right) \nonumber \\
&+ \log(k_{0} \xi) \theta\left( |\br|-k^{-1} \right),
\end{align}
where $k_0\to 0^+$. The regulator and the OPE coefficient it generates are sketched in \cref{fig:RigidBallIllus}. From the Wick contraction of exponential operators, the OPE coefficient follows directly:
\begin{align}
    f_{-1,1}^0(\br) =& \exp\left({{G_{k;\text{RS}}^0(\br)}}\right)\nonumber\\
    =& \left(\frac{|\br|^2+\xi^2}{\xi^2}\right)^{-1/(4\pi K)}\theta\left({\frac{1}{k}}-|\br|\right).\label{eq:f1-1}
\end{align}
Three properties of this regulator are essential for the consistency of the resulting RG flow.
First, the OPE integral is evaluated in real space, where it runs over a shell of radius $1/k$ and reduces to the two-point Green's function of the phase fluctuation within that shell. That correlator is positive definite, so the regulator enters as a multiplicative factor of definite sign, and the path integral weight $\exp(-\Delta S[\delta/\delta J])\,W[J]$ preserves the sign of $W[J]$ for any source configuration. This is the positivity condition that underlies regulator independence in the standard FRG. 
Second, the property $k\partial_k G_{k;\text{RS}}(0) = 0$ eliminates the linear source term in the flow equation of the vortex fugacity. Such a term would contribute $\propto k\partial_k G(0)\,y_k$ and compete with the BKT scaling.
Third, the parameter $k_0\to 0^+$ makes the OPE coefficient vanish outside the real-space cutoff, $f_{-1,1}^0({\bf r}) = k_0\xi \to 0$ for $|{\bf r}| > 1/k$.
In the infrared limit $k\to 0$ the cutoff radius $1/k\to\infty$ diverges and the OPE coefficient reduces to its standard CFT form $((|{\bf r}|^2+\xi^2)/\xi^2)^{-1/(4\pi K)}$.

Substituting \cref{eq:f1-1} back into \cref{eq:dKk,eq:dyk}, we derive the following explicit flow equations:
\begin{subequations}
\begin{align}
    &k{\frac{d}{dk}} K_k = -\pi \tilde{y}^2_k \left(\frac{1}{1+(k\xi)^2}\right)^{1/(4\pi K_k)},\label{eq:dKk2}\\
    &\tilde{y}_k=y_k \xi^2 \left({k\xi}\right)^{1/(4\pi K_k)-2},\label{eq:ytilde2}\\
    &k{\frac{d}{dk}}\tilde{y}_k=-\left(2- \frac{1}{4\pi K_k}\right)\left(1+\frac{k\,d\xi}{\xi \,dk}\right)\tilde{y}_k,\label{eq:dyk2}
\end{align}
\end{subequations}
When the vortex core is well resolved ($1/k \gg \xi$), the factor $(1+({k\xi})^2)^{-1}\to 1$ and \cref{eq:dKk2,eq:ytilde2,eq:dyk2} reduce to the standard Kosterlitz RG equations~\cite{Kosterlitz1977}. The critical condition $2=1/(4\pi K)$ yields $A_{l,k}\rho_{0,k}/T_c = 2m/\pi$, in agreement with Kosterlitz's original result. \Cref{app:appRigidBall} gives the ansatz including vortices of higher angular momentum and the corresponding flow equations.

\newsavebox{\figone}
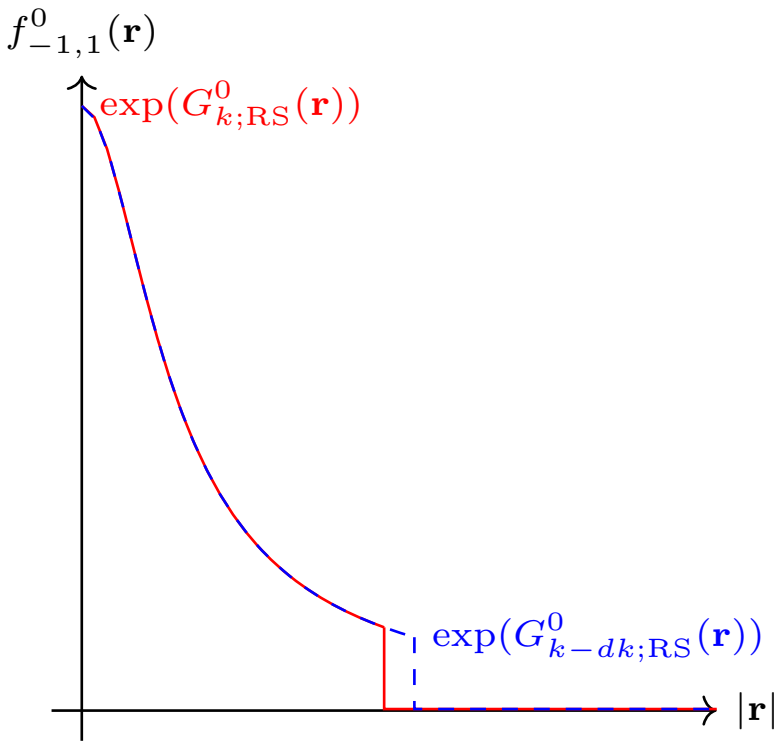
\begin{figure}[ht]
    \centering
\sbox{\figone}{\begin{tikzpicture}[font=\scriptsize, x=1.00cm, y=1.00cm, line width=0.5pt]
  \draw[->] (-0.2,0) -- (4.2,0) node[right] {$|\br|$};
  \draw[->] (0,-0.2) -- (0,4.2) node[above] {$f_{-1,1}^0(\br)$};

  \draw[color=red, domain=2:0]  plot (\x,{4*exp(-0.7*ln((0.25+\x*\x)/0.25))}) node[right] {$\exp(G_{k;\text{RS}}^0(\br))$} ;
  \draw[color=red] (2,{4*exp(-0.7*ln(17))}) -- (2,0.01) -- (4.2,0.01);

  \draw[dashed, color=blue, domain=0:2.2]    plot (\x,{4*exp(-0.7*ln((0.25+\x*\x)/0.25))}) node[right] {$\exp( G_{k-dk;\text{RS}}^0(\br))$};
  \draw[dashed, color=blue] (2.2,{4*exp(-0.7*ln((0.25+2.2*2.2)/0.25))}) -- (2.2,0.01) -- (4.2,0.01);
\end{tikzpicture}}
    \makebox[0.3\textwidth][c]{\usebox{\figone}}
    \caption{Illustration of the OPE relation under the regulated Green's function. As the momentum scale is lowered from $k$ to $k-dk$, the change in the OPE coefficient is non-vanishing only within a circular shell of radius $1/k$. This shell contribution generates the source term on the right-hand side of \cref{eq:dKk}.}
    \label{fig:RigidBallIllus}
\end{figure}  

Combining \cref{eq:dAl,eq:dKk,eq:dyk} gives the full set of flow equations. The flows of $A_{l,k}$ and of the vortex fugacity $\tilde{y}_k$ are
\begin{subequations}
    \begin{align}
        &k\frac {d}{dk}A^{-1}_{l,k}=-\frac{m\beta\epsilon_k^2}{\pi\rho_{0,k}}n_B(1+n_B) -  \frac{4\pi^3\beta\rho_{0,k}\tilde{y}^2_k}{m  (1+({k\xi})^2)^s  },\label{eq:dAlp}\\
        &k\frac{d}{dk}\xi = -\frac{1}{2}\left(\frac{k\,dg}{g\,dk} + \frac{k\,dA_{v,k}}{A_{v,k}\,dk}  +\frac{k\,d\rho}{\rho\,dk}\right)\xi,\\
        &k\frac{d}{dk}\tilde{y}_k=-\left(2- s\right)\left(1+\frac{k\,d\xi}{\xi \,dk}\right)\tilde{y}_k.\label{eq:dykp}
    \end{align}
\end{subequations}
where $s={{\pi\beta\rho_{0,k}A_{l,k}}/{m}}=1/(4\pi K_k)$ is the dimensionless scaling factor.
These equations are supplemented by the flow equations for $\rho_{0,k}$, $g_k$, and $A_{v,k}$, which remain as given in \cref{eq:drho,eq:dg,eq:dAv}. 

Ref.~\cite{Felix2022} computes OPE coefficients from the FRG via a passive flow, in which the coefficients are extracted as observables but do not feed back into the RG equations. Here the OPE relation that follows from the Gaussian contraction of the vertex operators is fed back into the flow as a structural constraint that closes the equations for the stiffness and vortex fugacity.

\section{\label{sec:BCS}Attractive Fermi gas}

We now apply the vFRG to a two-component Fermi gas in two dimensions. The fermionic sector follows Diehl et al.~\cite{Diehl2007, Floerchinger2008, Diehl2010, Boettcher2012}, who developed a functional RG description of the BEC-BCS crossover that treats few-body and many-body physics within a single formalism. The system is described by the Hamiltonian:
\begin{align}
H_F=&\sum_{\mathbf{k},\sigma=\uparrow,\downarrow} \frac{k^2}{2m_F}c_{\mathbf{k},\sigma}^\dagger c_{\mathbf{k},\sigma} +\sum_{\mathbf{k}} \left(\frac{\mathbf{k}^2}{4m_F} + \epsilon_b\right)d_{\mathbf{k}}^\dagger d_{\mathbf{k}}\nonumber\\
&+ \left(h\sum_{\mathbf{k},\mathbf{p}}d_{\mathbf{p}}^\dagger c_{\mathbf{p}/2-\mathbf{k},\downarrow}c_{\mathbf{p}/2+\mathbf{k},\uparrow}+\text{h.c.}\right),\label{eq:Hf}
\end{align}
where the coupling $h$ is large on the Fermi scale, $m_F h/k_{F,n}\gg 1$. The parameter $\epsilon_b$ is related to the physical binding energy $\epsilon_B$ of the bound state (which exists in two dimensions for any attractive short-range interaction) via the renormalization relation $-\epsilon_b/h^2 = (m_F/(2\pi))\log(\sqrt{m_F \epsilon_B}/\Lambda)$. In two-dimensional scattering, the physical binding energy $\epsilon_B$ is related to the fermionic scattering length $a_F$ by $\epsilon_B = 4/(\ee^{2\gamma} m_F a_F^2)$~\cite{Petrov2001,Levinsen2015}.

The wave vector $k_{F,n}=\sqrt{2\pi n_\text{tot}}$ and the Fermi energy $E_F=k_{F,n}^2/(2m_F)$ are set by the total particle density $n_\text{tot}$. The subscript marks a scale fixed by the total particle number, as distinct from the Fermi wave vector $k_F$ set by the chemical potential in \cref{eq:GferReg}. The operator $d^\dagger$ creates a bosonic dimer, and $c^\dagger_{\mathbf{k},\sigma}$ creates a fermion of spin $\sigma$. The dimer field is treated within the vFRG. We use the vFRG parameters listed in \cref{tab:vfrg}.
\begin{table}[ht]
    \centering
    \small
    \caption{Parameters of the vFRG description of the dimer field.}
    \label{tab:vfrg}
    \begin{tabular}{@{}ll@{}}
    \hline
    Symbols& Physical meaning\\
    \hline
        $m=2m_F$& Dimer mass \\
        $g$& Effective dimer-dimer interaction\\
        $\rho_{0,k}$& Quasi-condensate dimer density\\
        $A_{l,k}$& Dimer superfluid density fraction\\
        $A_{v,k}$& Dimer density mode dispersion renormalization\\
        $\xi$& Healing length and vortex core radius (\cref{eq:heal})\\
        $y_k$& Vortex fugacity\\
        \hline
    \end{tabular}
\end{table}

In the absence of a $d$-boson superfluid, fermionic loop corrections are accurately described by standard Feynman diagrams:
\begin{subequations}\label{eq:FerThrm}
    \begin{align}
&\begin{tikzpicture}[baseline=-\the\dimexpr\fontdimen22\textfont2\relax]
\begin{feynhand}
\vertex (a) at (-1.7,0){};
\vertex[dot] (a1) at (-1,0){};
\vertex[dot] (c1) at (0.3,0){};
\vertex (c) at (1,0){};
    \graph{(a1)--[fer,in=90, out=90, edge label' = $\uparrow$, blue](c1), (a1)--[fer,in=270,out=270, edge label = $\downarrow$,red](c1), (a)--[chabos, in=180,out=0, edge label=$i\omega_n$](a1),(c1)--[chabos,in=180,out=0, edge label=$i\omega_n$](c)};
\end{feynhand}
\end{tikzpicture}=k\frac{d\epsilon_b}{dk}+\frac{2i\omega_nk}{h}\frac{dh}{dk}+{\cal O}((i\omega_n)^2),\label{eq:dselfEng}
\\
&\begin{tikzpicture}[baseline=-\the\dimexpr\fontdimen22\textfont2\relax]
\begin{feynhand}
\vertex (a) at (-1.5,0.5){};
\vertex (b) at (-1.5,-0.5){};
\vertex[dot] (a1) at (-1,0.5){};
\vertex[dot] (b1) at (-1,-0.5){};
\vertex[dot] (c1) at (0.5,0.5){};
\vertex (c) at (1,0.5){};
\vertex[dot] (d1) at (0.5,-0.5){};
\vertex (d) at (1,-0.45){};
\graph{(a1)--[plain,in=135,out=315,edge label'=$\downarrow$,red,with arrow=0.25](d1),(b1)--[plain,in=225,out=45,edge label'=$\downarrow$,red,with arrow=0.25](c1),(a1)--[fer,in=180,out=0,edge label'=$\uparrow$,blue](c1),(b1)--[fer,in=180,out=0,edge label=$\uparrow$,blue](d1),(a)--[chabos,in=180,out=0](a1),(b)--[chabos,in=180,out=0](b1),(c1)--[chabos,in=180,out=0](c),(d1)--[chabos,in=180,out=0](d)};
\end{feynhand}
\end{tikzpicture}=k\frac{dg}{dk},\label{eq:dgFer}
\end{align}
\end{subequations}
The external lines denote the dimer field, and $i\omega_n=2\pi i n/\beta$ is the Matsubara frequency for the bosonic field.

The field strength renormalization coefficient $Z_d$ flows with $h$:
\begin{align}
    \frac{k}{Z_d}{\frac{dZ_d}{dk}}={\frac{2k}{h}}{\frac{dh}{dk}}.
\end{align} 
In equilibrium, $2\,\text{fermions} \leftrightarrow 1\,\text{dimer}$, so the chemical potentials of the dimers and of the fermions satisfy $\mu_b = 2\mu_F$~\cite{Diehl2010}; here the dimer chemical potential $\mu_b$ plays the role of $\mu$ in \cref{sec:anszt}.
As $\epsilon_b$ decreases, the quasi-condensate density $\rho_{0,k} = \max(0, (\mu_b - \epsilon_b)/(Z_d g))$ becomes positive and the gas condenses.

The fermion bubble of \cref{eq:dselfEng} also depends on the external dimer momentum $p$. This dependence gives a strong correction to the dimer dispersion, especially on the BCS side~\cite{Chen2005, Wu2025}. Treating the BCS regime therefore requires expanding the dimer self-energy to second order in $p$. Before condensation, this correction defines the Cooper-pair mass renormalization $Z_m$. In the condensed phase the same expansion splits into a normal and an anomalous dimer self-energy, which renormalize the parameters $A_{l,k}$ and $A_{v,k}$. \Cref{app:p2} gives the details.

In the superfluid phase, the order parameter is given by $|\langle d\rangle|=\sqrt{\rho_{0,k}}$ in the mean-field limit. 
At finite temperature the order parameter is not stationary under the flow. Inserting a single field operator $\psi(x_0)$ into the path integral and evaluating the resulting shift of the action yields the correction:
\begin{align}
k\frac{d}{dk}\log\left(\frac{|\langle d\rangle|}{\sqrt{\rho_{0,k}}}\right) = \frac{Z_m m}{4\pi A_{l,k}\rho_{0,k}}\,E_k\,n_B(E_k).
\end{align}
The right-hand side carries the Bose factor $n_B$. The Cooper-pair mass renormalization $Z_m$ (\cref{app:p2}) enters the numerator because it corrects the effective mass of the condensed pairs, $m\to Z_m m$ with $m=2m_F$ the pair mass. The quasiparticle dispersion $E_k$ and the Bose-Einstein distribution $n_B(E_k)$ are evaluated with the same $Z_m$-corrected dispersion. In the infrared limit $k\to0$ at $T>0$, $E_k n_B(E_k)$ tends to $T$ and the right-hand side tends to $mT/(4\pi\rho_s)$ with the superfluid density $\rho_s=A_{l,k}\rho_{0,k}/Z_m$. The order parameter therefore vanishes algebraically, $|\langle d\rangle|\propto k^{mT/(4\pi\rho_s)}$, with a positive exponent at any temperature $T>0$ so that $|\langle d\rangle|\to0$ as $k\to0$. At $T=0$ it reaches a finite value. This reproduces the Mermin-Wagner theorem within a single flow. The decay is spread over the flow rather than concentrated at one scale, so the order parameter remains finite at intermediate scales. This defines a pseudogap regime, in which phase coherence extends over a finite length without global order. The equation diagnoses this regime and does not feed the flow equations. \Cref{app:singleBoson} gives the details of the derivation.

Applying the functional renormalization group to the fermionic sector~\cite{Diehl2010}, we derive the flow equations for the density correction $\rho_{0,k;f}$ generated by the fermionic loop, for the coupling $g$, and for $h$:
\begin{subequations}\label{eq:FerCond}
    \begin{align}
    &k{\frac{d\rho_{0,k;f}}{dk}} = -\sum_{i}\frac{mh^2|\epsilon_{k_i}-\mu_F|(1-2n_{F,i})}{2\pi gE^f_{k_i}},\label{eq:debFersf}\\
    &k{\frac{dg}{dk}}=\sum_{i}\frac{mh^4|\epsilon_{k_i}-\mu_F|}{2\pi \left(E_{k_i}^f\right)^3}(2n_{F,i}-1-2\beta\partial_\beta n_{F,i})\label{eq:dgFersf}\\
    &\frac{2k}{h}{\frac{dh}{dk}}=-\sum_{i}\frac{mh^2|\epsilon_{k_i}-\mu_F|^3(1-2n_{F,i})}{4\pi \left(E^f_{k_i}\right)^3(\epsilon_{k_i}-\mu_F)}.
\label{eq:dZFersf}
\end{align}
\end{subequations}
Here, $E_k^f=\sqrt{(\epsilon_k-\mu_F)^2+(h|\langle d\rangle|)^2}$ is the Bogoliubov dispersion energy, and $n_{F,i}=(\exp(\beta E^f_{k_i})+1)^{-1}$ is the Fermi-Dirac distribution at $E^f_{k_i}$. \cref{eq:debFersf,eq:dgFersf} neglect the correction from $Z_d$. The role of $Z_d$ is discussed in \cref{app:Zrenorm}.

Unlike the bosonic FRG, where the IR singularity occurs at $|\mathbf{p}|^2=0$, the singularity in the fermionic FRG lies at the Fermi surface, $\epsilon_{\mathbf{p}}=\mu_F$. We therefore employ the following IR-regulated Green's function:
\begin{subequations}\label{eq:GferReg}
    \begin{align}
&G^F_k(\mathbf{p}) = G^F(\mathbf{p})\theta\left(|\mathbf{p}^2-k_F^2|-k^2{\frac{\Lambda^2-k_F^2}{\Lambda^2}}\right),\\
&k^2_{p/h}=k_F^2\pm(\Lambda^2-k_F^2)\frac{k^2}{\Lambda^2},
\end{align}
\end{subequations}
where $k_F=\sqrt{\text{Max}(0,\,2m_F\mu_F)}$ is the Fermi wave vector set by the chemical potential, distinct from $k_{F,n}$ of \cref{sec:BCS}. The quantities $\epsilon_{k_i}$ and $E_{k_i}^f$ in \cref{eq:debFersf,eq:dgFersf,eq:dZFersf} correspond to $\epsilon_\mathbf{p}$ and $E^f_\mathbf{p}$ evaluated at the momentum shells $\mathbf{p}^2=k_p^2$ or $\mathbf{p}^2=k_h^2$. When $k_p^2 \geq 2k_F^2$ only the particle branch $k_p$ contributes, whereas for $k_p^2 < 2k_F^2$ both the particle ($k_p$) and hole ($k_h$) branches enter the sum. Although the sharp cutoff in \cref{eq:GferReg} differs from the smooth Litim regulator~\cite{Litim2001PRD} commonly employed in fermionic FRG studies, the choice of regulator is not expected to affect the universal features of the BKT transition, which are governed by the infrared flow of the bosonic sector. The UV cutoff $\Lambda$ enters only through the initial conditions of the flow and drops out of all physical observables in the limit $\Lambda \gg k_F$.

The flow couples the fermionic quasiparticles to the composite boson field $d$. In the ultraviolet, fermions interact with thermal fluctuations of the uncondensed boson field, and the boson parameters evolve under fermionic loops, as in \cref{eq:FerThrm}. When the system enters the superfluid phase, the fermionic contributions take the broken-symmetry forms of \cref{eq:FerCond}. These forms describe the fermionic feedback throughout the flow and reduce to \cref{eq:FerThrm} for $\rho_{0,k} \to 0$. At the condensation scale we switch the description from the thermal bosonic sector to the vFRG ansatz of the condensate. There the phase-amplitude representation captures the BKT physics while the fermions continue to renormalize the parameters.

The switch to the vFRG description occurs at the scale $k = k_c$ where $\rho_{0,k}$ first becomes positive, signaling the mean-field onset of quasi-condensation. There the quasi-condensate density is still small, so the vortex core size $\xi = (2m Z_m A_{v,k} g \rho_{0,k})^{-1/2}$ is much larger than the real-space length scale $1/k$, where $Z_m$ is the Cooper-pair mass renormalization of \cref{app:p2}, frozen at the switch. 
The real-space flow is integrated throughout, but the OPE coefficient that carries the vortex-induced correction to the stiffness contains the factor $(1+{(k\xi)}^{2})^{-1/(4\pi K_k)}$ of \cref{eq:f1-1}.
For $k\xi \gg 1$ this factor vanishes, so the $\tilde{y}_k^2$ term in \cref{eq:dAlp} is strongly suppressed while the vortex fugacity itself keeps evolving.
When $\rho_{0,k}$ grows and the core becomes resolved ($k\xi \lesssim 1$), the OPE factor recovers its bare scaling form and the full BKT renormalization of the stiffness sets in.
The interpolation is therefore controlled by the single dimensionless parameter $k\xi$, with no artificial threshold. The vortex renormalization switches on when the core is resolved. Below $k_c$ the fermions, the density modes, and the vortices are integrated together. The switch is a change of description along the flow, not a transfer of the stiffness to a separate Kosterlitz-Thouless analysis without feedback.

The total particle density of the balanced two-component gas is the sum of the fermionic and bosonic contributions:
\begin{align}
    n_\text{tot}=\sum_{\sigma=\uparrow,\downarrow}n_{\text{f},\sigma} + 2(\rho_{0,k} + \rho_{\text{th}}),\label{eq:ntot}
\end{align}
where $n_{\text{f},\sigma}$ is the density of fermions with spin $\sigma$. Before condensation the bosonic sector consists of thermal, uncondensed dimers whose density $\rho_{\text{th}}$ evolves under the RG flow. At the onset of condensation the flow of $\rho_{\text{th}}$ stops, but its accumulated value remains in the total number, and the boson number is supplied by the quasi-condensate density $\rho_{0,k}$, whose flow equation already accounts for the thermal population of the quasi-condensate modes. No explicit field-strength renormalization factor $Z_d$ appears in the bosonic contribution because this renormalization is absorbed in the flow equations. The convergence of $T_c$ in the single-channel limit $h\to\infty$ at fixed total number supports this prescription.
Since the derivative expansion discards the detailed momentum- and frequency-resolved information of the spectrum, the fermion densities and the thermal dimer density are computed via a passive flow approach~\cite{Diehl2010,Faigle2021,faigle2023}:
\begin{align}
    &k\partial_kn_{\text{f},\sigma} = k\partial_k\text{Tr}\Big[G_{k,\sigma}^F\Big],\\
    &k\partial_k\rho_{\text{th}}=k\partial_k\text{Tr}\Big[G^{B}_{k,d}\Big]
\end{align}
where $G_{k,\sigma}^F=-\langle {\cal T}c_{\sigma}c_{\sigma}^\dagger\rangle$ and $G^B_{k,d}=-\langle{\cal T} d d^\dagger\rangle$ are the normal Green's functions of the fermionic and dimer fields, respectively. 

\section{\label{sec:results}Results}

\subsection{\label{sec:becRes}BEC result}

\begin{figure}[t]
    \centering
    \includegraphics[width=0.49\textwidth]{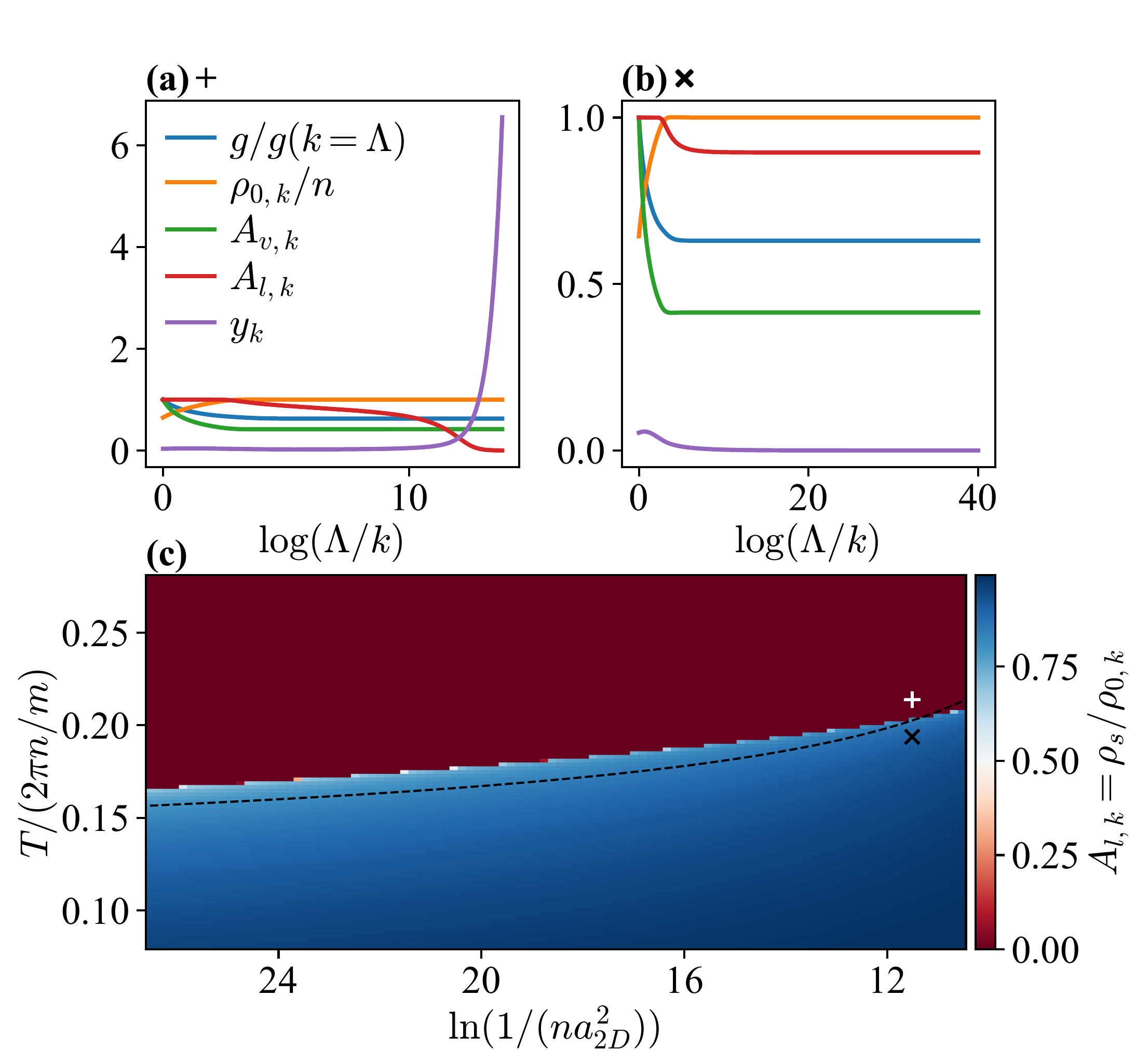}
    \caption{(a, b) Renormalization-group flows of $g/g(k=\Lambda)$, $\rho_{0,k}/n$, $A_{v,k}$, $A_{l,k}$, and the vortex fugacity $y_k$ for a Bose gas at $\ln(1/(n a_{2D}^2))=11.5$, where $n=\rho_{0,k\to0}$ is the boson density. The horizontal axis runs from the ultraviolet, $\log(\Lambda/k)=0$, to the infrared. (a) Flow in the normal phase at $T=0.21\,(2\pi n/m)$, marked in (c) by a white ``$+$''. The vortex fugacity $y_k$ grows exponentially and becomes relevant, driving the superfluid fraction $A_{l,k}$ to zero. (b) Flow in the superfluid phase at $T=0.19\,(2\pi n/m)$, marked in (c) by a black ``$\times$''. The vortex fugacity $y_k$ decays exponentially to zero and becomes irrelevant, while $A_{l,k}$ saturates to a finite constant. (c) Superfluid fraction $A_{l,k\to0}$ in the plane of temperature and scattering length. The phase diagram separates into a normal phase, where $A_{l,k}\to0$, and a superfluid phase with a finite $A_{l,k}$. The boundary between the two phases is the BKT transition, at which the superfluid fraction exhibits the universal jump. The black dashed line is the Monte Carlo result of Refs.~\cite{Prokofev2001,Prokofev2002}.}
    \label{fig:becKTphase}
\end{figure}

As a benchmark, we first turn to the description of a single-component Bose gas. Combining \cref{eq:flowBEC,eq:flowVFRG} gives the complete set of vFRG equations for this case. This coupled system captures the interplay between quantum fluctuations and topological defects and yields the flows of the quasi-condensate density $\rho_{0,k}$, the interaction $g_k$, the stiffness $A_{l,k}$, and the vortex fugacity $y_k$. \cref{fig:becKTphase}~(a, b) shows representative RG flow trajectories, which display the distinct scaling in the normal and superfluid regimes.

Identifying the asymptotic value of $A_{l,k}$ with the macroscopic superfluid fraction maps the BKT phase boundary in \cref{fig:becKTphase}~(c). The plot divides into a low-temperature superfluid region, where $A_{l,k}$ flows to a finite constant, and a high-temperature normal region, where vortex proliferation drives $A_{l,k}$ to zero. At the boundary, the superfluid fraction drops discontinuously from a finite value to zero, which is the universal jump of the stiffness and the hallmark of the BKT transition. This agreement shows that the vFRG captures the topological nature of the transition in the bosonic limit. The black dashed line in \cref{fig:becKTphase}~(c) is the Monte Carlo result of Refs.~\cite{Prokofev2001,Prokofev2002} for the critical density, $n_c=(mT_c/2\pi)\ln(\xi_{\rm MC}/mU)$ with the dimensionless constant $\xi_{\rm MC}=380$. Here $U$ is the coupling $g$ at the ultraviolet cutoff $\Lambda=10\sqrt{4\pi n}$ of the flow.

\subsection{\label{sec:bcsRes}Two-component Fermi gas}

The flow evolves through the fermionic quasiparticle sector at large RG scales and then transitions into the collective Cooper-pair sector. In the ultraviolet it is dominated by the effective renormalization of the fermionic chemical potential and pairing interaction. As $k$ decreases and Cooper pairs form, the relevant degrees of freedom shift from fermions to composite bosons.

\begin{figure}[t]
    \centering
    \includegraphics[width=0.49\textwidth]{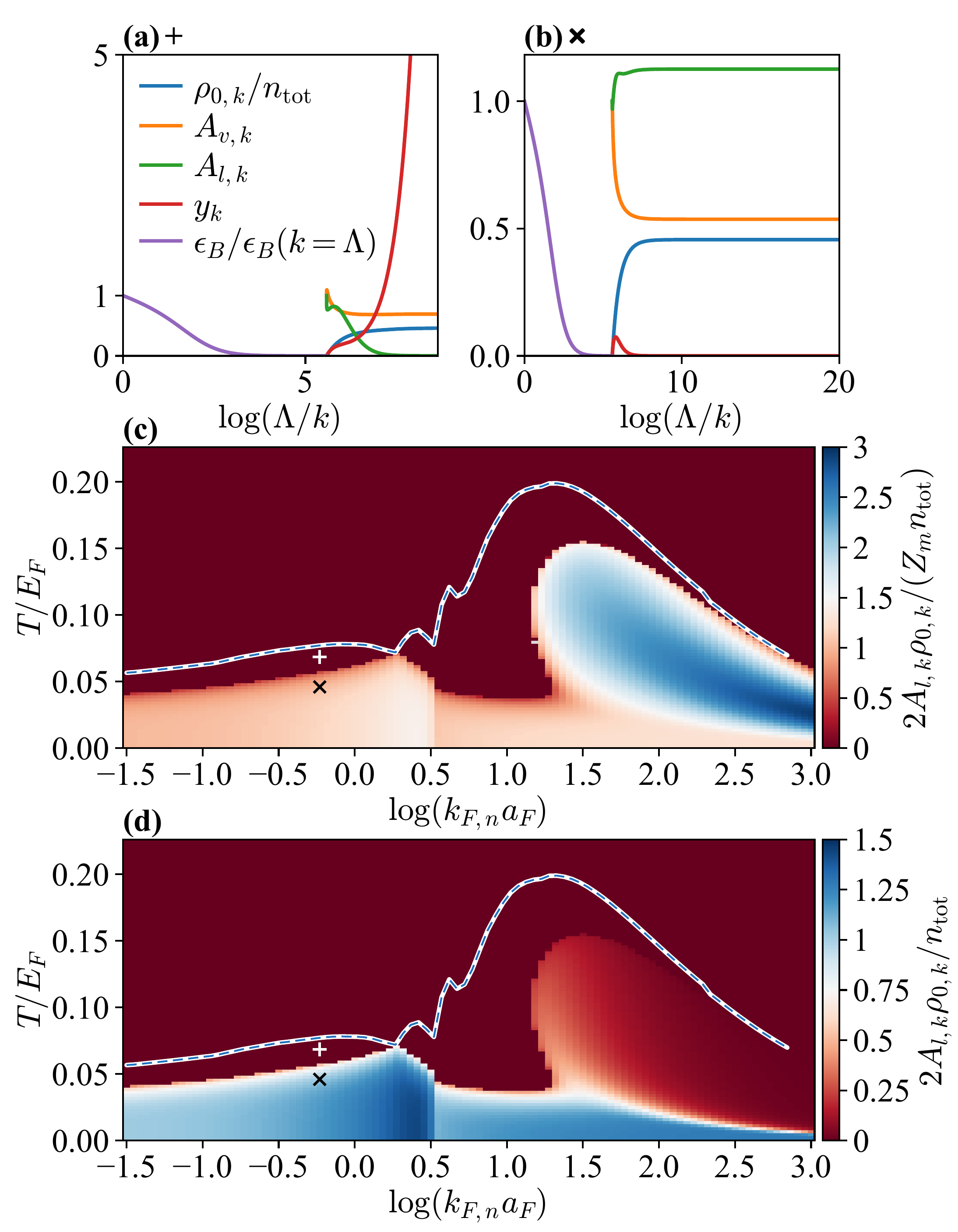}
    \caption{vFRG flows and stiffness maps for a two-component Fermi gas at fixed total density $n_\text{tot}=k_{F,n}^2/(2\pi)$, with $E_F=k_{F,n}^2/(2m_F)$ and coupling $m_F h/k_{F,n}=100$ (broad resonance). (a, b) Flows at $\log(k_{F,n} a_F)=-0.23$ of $\rho_{0,k}/n_\text{tot}$, $A_{v,k}$, $A_{l,k}$, the vortex fugacity $y_k$, and $\epsilon_B/\epsilon_B(k=\Lambda)$ versus $\log(\Lambda/k)$, from the ultraviolet ($0$) to the infrared. The curves of $A_{l,k}$, $A_{v,k}$, $\rho_{0,k}$, and $y_k$ begin at the switching scale $k_c$, where the thermal Cooper-pair flow switches to the vFRG equations. (a) Normal phase at $T=0.068\,E_F$, marked in (c, d) by a white ``$+$''. (b) Superfluid phase at $T=0.046\,E_F$, marked in (c, d) by a black ``$\times$''. (c) Map of $2A_{l,k\to0}\rho_{0,k\to0}/(Z_m n_\text{tot})$ in the plane of $\log(k_{F,n} a_F)$ and $T/E_F$. (d) Map of $2A_{l,k\to0}\rho_{0,k\to0}/n_\text{tot}$ on the same grid. In (c, d) dark red marks zero stiffness. The boundary of the finite-stiffness region is the BKT boundary. The blue dashed line marks the quasi-condensate onset. There the fixed-density crossing $N_\text{tot}(\mu_F)=n_\text{tot}$ sits at the local minimum of $N_\text{tot}(\mu_F)$.}
    \label{fig:bcsKTphase}
\end{figure}

On the BEC side of the crossover, the thermal Cooper-pair flow switches to the vFRG flow at the condensation scale $k_c$, as the trajectories in \cref{fig:bcsKTphase}~(a, b) show. The panels follow the flow at $\log(k_{F,n} a_F)=-0.23$, where the dimers are molecule-like and $Z_m=1$. Above the BKT boundary, panel (a), the vortex fugacity $y_k$ grows under the flow and drives the superfluid fraction $A_{l,k}$ to zero. The vortices unbind and the phase is normal. Below the boundary, panel (b), $y_k$ decays and $A_{l,k}$ saturates at a finite value while the quasi-condensate density stays finite, $\rho_{0,k\to0}\approx0.46\,n_\text{tot}$. Phase fluctuations deplete the condensate without destroying it, as required by the Mermin-Wagner theorem in two dimensions. The phase is set by the competition between the vortex fugacity and the superfluid stiffness $A_{l,k}\rho_{0,k}$. A stiffness that dominates binds the vortices, whereas a fugacity that dominates unbinds them.

\begin{figure}[t]
    \centering
    \includegraphics[width=0.49\textwidth]{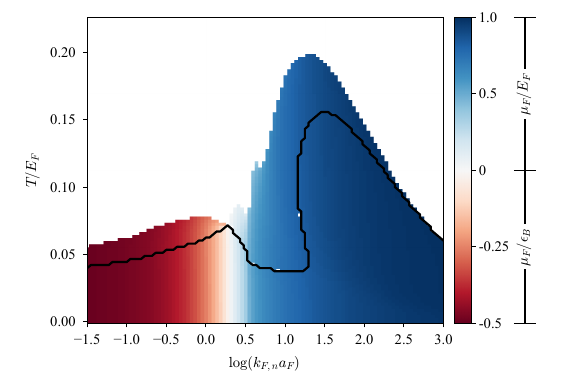}
    \caption{Fermion chemical potential $\mu_F$ at fixed total density $n_\text{tot}=k_{F,n}^2/(2\pi)$, with $E_F=k_{F,n}^2/(2m_F)$, in the plane of $T/E_F$ and $\log(k_{F,n} a_F)$, from the vFRG flow. The color scale is piecewise. The red half shows $\mu_F/\epsilon_B$ from $-0.5$ to $0$, the blue half $\mu_F/E_F$ from $0$ to $1$, with white at $\mu_F=0$. The white strip marks $\mu_F=0$. The black line is the BKT boundary. Regions without a quasi-condensate at the end of the flow are masked white.}
    \label{fig:bcsNtot}
\end{figure}

Fixing the total particle density at $n_\text{tot} = k_{F,n}^2/(2\pi)$ (defining the Fermi energy $E_F=k_{F,n}^2/(2m_F)$), we map the stiffness across the phase diagram by varying the temperature and the binding energy $\epsilon_B$, or equivalently the fermion-fermion scattering length $a_F$. The BKT boundary in \cref{fig:bcsKTphase}~(c) reaches its local maximum $T_c\approx0.07\,E_F$ at $\log(k_{F,n} a_F)=0.27$, the characteristic feature of the 2D BEC-BCS crossover. In \cref{fig:bcsNtot} this local maximum lies near the white strip $\mu_F=0$. In the deep BEC regime, $T_c$ decreases very slowly with increasing interaction strength, consistent with the double-logarithmic scaling of a weakly interacting 2D Bose gas. On the BCS side the boundary is non-single-valued beyond $\log(k_{F,n}a_F)\approx1$. A low-temperature superfluid branch and a separate high-temperature region coexist, and the upper edge of the latter reaches $T_c\approx0.15\,E_F$ near $\log(k_{F,n}a_F)=1.4$--$1.5$.

The two maps of \cref{fig:bcsKTphase}~(c, d) isolate the origin of the large BCS-side stiffness. Comparing them shows that the quasi-condensate density $\rho_{0,k\to0}$ drops drastically toward the BCS side: along the low-temperature superfluid it falls from $0.49\,n_\text{tot}$ at $\log(k_{F,n}a_F)=-1$ to $0.02\,n_\text{tot}$ at $\log(k_{F,n}a_F)=2.5$. Panel (d) shows $2A_{l,k\to0}\rho_{0,k\to0}/n_\text{tot}$, which along the low-temperature superfluid stays at $1.0$--$1.4$ across the whole crossover: the decrease of $\rho_{0,k\to0}$ is compensated by the increase of $A_{l,k}$, which grows by a factor of about 30 over the same range. Panel (c) divides the same quantity by $Z_m$ and reaches $\approx3$ at the BCS edge of the grid. The enhancement is therefore the mass correction, not a large condensate fraction. On the BCS side $Z_m\ll1$ at intermediate temperature (for example $Z_m\approx0.05$ at $\log(k_{F,n}a_F)=2.5$ and $T/E_F\approx0.02$), while $Z_m=1$ on the BEC side and at the lowest temperatures. The physical stiffness scales as $A_{l,k}\rho_{0,k}/Z_m$, so a small $Z_m$ means a large stiffness. This ratio is the only physical combination. The curvatures are invariant under $Z_m\to\lambda Z_m$, $A_{l,k}\to\lambda A_{l,k}$, $A_{v,k}\to A_{v,k}/\lambda$ (\cref{app:p2}), and the redundancy is fixed there by assigning the precondensation dispersion-curvature corrections to $Z_m$.

The blue dashed line in \cref{fig:bcsKTphase}~(c, d) marks the quasi-condensate onset, the upper boundary of the vortices phase. The BKT boundary of \cref{fig:scaleVsTc} lies below it, at the edge of the finite-stiffness region. Between the two, the quasi-condensate density is finite but the stiffness vanishes. This dark-red band is the vortices phase of \cref{fig:scaleVsTc}, where unbound vortices destroy superfluidity. The band is wide on the BEC side (about $0.02\,E_F$ at $\log(k_{F,n}a_F)=-1$) and shrinks deep on the BCS side (about $0.005\,E_F$ at $\log(k_{F,n}a_F)=2.5$). Deep in the BCS regime the condensation therefore bypasses the BKT suppression window. The fermionic degrees of freedom dominate, and the condensate turns superfluid almost as soon as it forms. The high-temperature region beyond $\log(k_{F,n}a_F)\approx1$ has a related origin. On the BCS side the Cooper-pair effective mass is small, which enlarges the healing length and hence the vortex core size and suppresses vortex proliferation. This suppression outweighs the thermal unbinding and extends superfluidity to higher temperature.

\Cref{fig:bcsNtot} maps the fermion chemical potential of the condensed phases at fixed total density. At each temperature and coupling, $\mu_F$ is set by $N_\text{tot}(\mu_F)=n_\text{tot}$ on the stable condensed branch of the flow. The colored region covers the vortices phase and the superfluid, where the quasi-condensate density $\rho_{0,k}$ stays finite at the end of the flow. The white region has zero quasi-condensate density and corresponds to the thermal gas and the precondensate of \cref{fig:scaleVsTc}. The white strip at $\mu_F=0$ marks the BEC-BCS crossover of the condensed phase. There the chemical potential reaches the bottom of the fermion band and the Fermi wave vector $k_F$ vanishes. Toward the deep BEC limit the chemical potential approaches $\mu_F/\epsilon_B=-0.5$ as $T\to0$, the value set by the two-body bound state through $\mu_b=2\mu_F$. The black line is the BKT boundary shared with \cref{fig:scaleVsTc} and \cref{fig:bcsKTphase}~(c). Across this boundary $\mu_F$ changes smoothly, with no resolved jump, although the superfluid stiffness jumps discontinuously. The BKT transition is therefore continuous in the chemical potential.

Our local maximum critical temperature, $T_c/E_F\approx0.07$, lies about a factor of two below the largest value measured by Murthy et al., $T_c/E_F\approx0.16$~\cite{Murthy2015}. On the BCS side the upper edge of the high-temperature region, $T_c/E_F\approx0.15$, lies above the continuum-limit auxiliary-field quantum Monte Carlo estimates $T_c/E_F=0.11(2)$, $0.09(2)$, and $0.06(2)$ at $\log(k_{F,n}a_F)=1.0$, $1.3$, and $1.8$~\cite{Ramachandran2024PRL, Ramachandran2025}. These values were obtained by finite-size scaling. The low-temperature branch of our boundary lies below them. The pairing-fluctuation calculation of Wu et al.~\cite{Wu2025} includes the particle-hole channel, which screens the pairing interaction. The screening renormalizes the effective scattering length, so its effect is a shift of the $T_\text{BKT}$ curve along the coupling axis toward the BEC regime rather than a reduction of $T_\text{BKT}$ itself. The shift is largest in the BCS limit and vanishes toward the BEC limit. This acts in the opposite direction to the mass correction $Z_m$, which raises our BCS-side boundary. Their coupling axis is $\log(k_F a_{2D})$ with $\epsilon_B=1/(m_F a_{2D}^2)$, related to ours by $\log(k_F a_{2D})=\log(k_{F,n}a_F)+\gamma-\log 2$, so the comparison is qualitative. On the BEC side, the transition temperature was measured from the critical velocity for superfluid flow, $T_c/T_F=0.094(4)(20)$ at $\log(k_F a_{2D})\approx-2.9$~\cite{Sobirey2021Science}, an interaction deeper into the BEC regime than the range of our flow.
Our result also lies below the upper bound $T_{BKT}/E_F \lesssim 0.125$ obtained by Bighin and Salasnich~\cite{Bighin2016prb} from Gaussian pair fluctuations combined with the Kosterlitz-Nelson criterion. The vFRG yields a lower transition temperature because it treats vortex fluctuations as explicit dynamical degrees of freedom, which further suppress the superfluid stiffness beyond the Gaussian level. The finite vortex core radius assumed here may also contribute to this difference. We model each vortex as an impenetrable disk of radius $\xi$ and take the minimum stable spacing between adjacent vortices to be of order $2\xi$, which bounds the vortex density by close packing. This choice is not unique. The precise spacing factor depends on the energetic details of the vortex-vortex interaction, and a different ultraviolet prescription could modify the vortex fugacity and shift the predicted $T_c$. The shape of the phase boundary is also consistent with the experimental equation of state measured across the 2D BEC-BCS crossover~\cite{Boettcher2016}. Our results complement the FRG study of Faigle-Cedzich et al.~\cite{Faigle2021}, who investigated the dimensional crossover from three to two dimensions.

\section{\label{sec:nmu}Phases at fixed particle number}

\begin{figure}[t]
    \centering
    \includegraphics[width=0.49\textwidth]{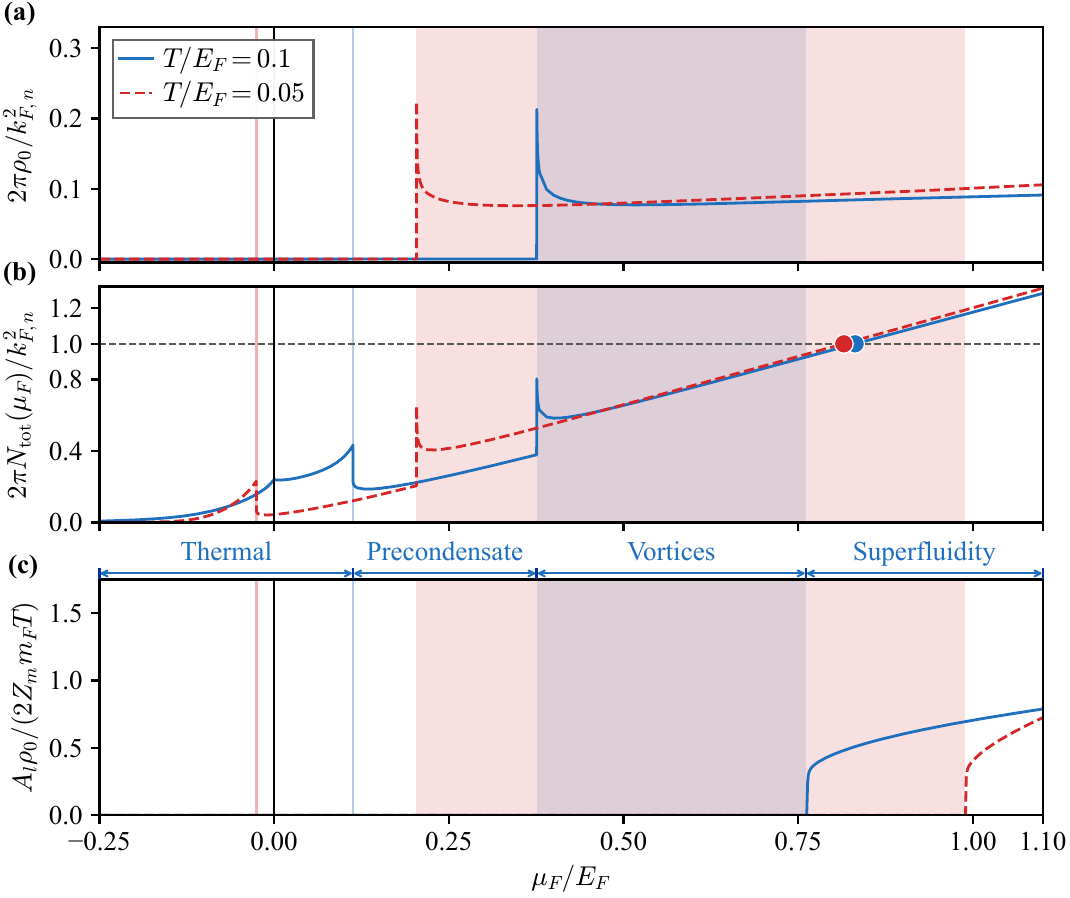}
    \caption{Quasi-condensate density, total particle density, and stiffness versus the fermion chemical potential $\mu_F/E_F$ at $\log(k_{F,n}a_F)=1.2$, for $T/E_F=0.1$ (blue solid) and $0.05$ (red dashed), at fixed total density $n_\text{tot}=k_{F,n}^2/(2\pi)$ with $E_F=k_{F,n}^2/(2m_F)$. (a) $2\pi\rho_0/k_{F,n}^2$, with $\rho_0=\rho_{0,k\to0}$. (b) $2\pi N_\text{tot}(\mu_F)/k_{F,n}^2$. The dashed line marks $N_\text{tot}=n_\text{tot}$, the circle the fixed-density crossing. (c) The stiffness $A_{l,k\to0}\rho_{0,k\to0}/(2Z_m m_F)$ in units of $T$. Light red and light blue vertical lines: Thouless criterion at the end of the thermal flow, for $T/E_F=0.05$ and $0.1$. Black vertical line: $\mu_F=0$. Transparent regions: vortices phase, from the onset of $\rho_0$ to the onset of the stiffness.}
    \label{fig:nmu}
\end{figure}

Cold-atom experiments operate at fixed particle number rather than fixed chemical potential. The flow, by contrast, is formulated at fixed chemical potential. The chemical potential of the fixed-density system is obtained by numerical inversion of $N_\text{tot}(\mu_F)$. \Cref{fig:nmu} therefore scans $\mu_F$ at $\log(k_{F,n}a_F)=1.2$, for $T/E_F=0.1$ and $0.05$, and shows the quasi-condensate density, the total particle density, and the stiffness. The four phases of \cref{fig:scaleVsTc} appear in sequence along $\mu_F$: thermal gas, precondensate, vortices phase, and superfluid. The first three are normal phases, but the vortices phase can have a finite quasi-condensate density.

Panel (a) shows the quasi-condensate density $\rho_0=\rho_{0,k\to0}$ in units of $n_\text{tot}$. Panel (b) shows the total particle density $N_\text{tot}(\mu_F)$ in the same units. The dashed line marks $N_\text{tot}=n_\text{tot}$, the circle the fixed-density crossing. Panel (c) shows the stiffness $A_{l,k\to0}\rho_{0,k\to0}/(2Z_m m_F)$ in units of $T$.

The light red and light blue vertical lines mark the end of the thermal flow, for $T/E_F=0.05$ and $0.1$, where the dimer self-energy meets the Thouless criterion. At fixed $\mu_F$, the temperature at which the flow meets this criterion is the mean-field transition temperature. The black vertical line is $\mu_F=0$, where the Fermi wave vector $k_F$ vanishes. To its left the thermal gas has no Fermi sea. The transparent regions run from the onset of $\rho_0$ to the onset of the stiffness.

Left of the Thouless line the system is a thermal gas. Between the Thouless line and the left edge the quasi-condensate density is zero, the precondensate. Within the transparent regions the system is in the vortices phase. Beyond the right edge the stiffness is finite and the phase is superfluid. At $T/E_F=0.1$ the crossing lies in the superfluid region. At $T/E_F=0.05$ it lies in the vortices phase, between the low-temperature superfluid branch and the high-temperature superfluid region of the non-single-valued BKT boundary.

At fixed temperature, $N_\text{tot}(\mu_F)$ is non-monotonic. The uncondensed branch rises with $\mu_F$ and comprises the thermal gas (no pairing) and, between the Thouless line and the condensation onset, the precondensate, in which dimers are paired but the quasi-condensate density $\rho_{0,k\to0}$ is zero. Close to the Thouless line the uncondensed number grows without bound in the ideal gapless limit, so the thermal phase can satisfy $N_\text{tot}=n_\text{tot}$ arbitrarily close to the line; this rise is too narrow to be resolved in \cref{fig:nmu}. When the target line $n_\text{tot}$ lies within the range of $N_\text{tot}$ spanned by the precondensate segment, the fixed-density state is the precondensate. At the condensation onset the flow switches to the condensed branch and $N_\text{tot}$ drops discontinuously, then rises again. Because this drop is large, whenever the thermal and superfluid branches both cross $n_\text{tot}$ the condensed branch has the lower free energy and is the stable phase.

The thermal--precondensate transition is first order: $N_\text{tot}(\mu_F)$ drops discontinuously at the pairing chemical potential (the Thouless line). Both phases are normal, so the equilibrium is selected between them alone by the lower free energy. Let $\Omega(\mu_F,T)$ be the grand potential, with $N_\text{tot}=-\partial\Omega/\partial\mu_F$; at a crossing the free energy is $F=\Omega+\mu_F n_\text{tot}$. For the two crossings, $\mu_L$ on the thermal (uncondensed) branch and $\mu_R$ on the precondensate branch, the free energies differ by
\begin{equation}
F(\mu_R)-F(\mu_L)=-\int_{\mu_L}^{\mu_R}\big[N_\text{tot}(\mu)-n_\text{tot}\big]\,d\mu .
\label{eq:maxwell}
\end{equation}
The crossing with the lower $F$ is the equilibrium state. The two are degenerate when the area of $N_\text{tot}(\mu)$ above the line $N_\text{tot}=n_\text{tot}$ equals the area below --- the Maxwell equal-area construction. Solving this equal-area condition for the temperature gives the degeneracy temperature $T_M$; as a function of the coupling, $T_M$ traces the thermal-PC boundary of \cref{fig:scaleVsTc}. Above $T_M$ the precondensate is the equilibrium phase; below it the thermal gas is, and the precondensate is metastable, as shaded in \cref{fig:scaleVsTc}.

\section{\label{sec:con}Conclusions}

In this work, we have established the vFRG, a unified framework that describes the interplay between quantum fluctuations and topological defects in two-dimensional quantum gases. By combining the particle-vortex duality transformation with the Wetterich equation, we overcame the limitations of standard FRG implementations of the Popov action, which do not capture the non-perturbative physics of vortex unbinding.

A central technical innovation of our approach is the introduction of the hard-disk real-space regulator. This allowed us to exploit the OPE to derive closed flow equations for the superfluid stiffness and vortex fugacity. In the bosonic limit, these equations recover the Kosterlitz-Thouless flow equations and the universal jump of the superfluid density at the critical temperature.

Applying the formalism to the two-component Fermi gas, we have described the BEC-BCS crossover. The method switches from the high-energy fermionic flow, governed by Cooper-pair formation, to the low-energy bosonic flow, governed by the BKT mechanism. The fermionic flow reproduces the BCS pairing scale. The pairing instability sets the scale, and the BKT class is the universality class. This gives the phase diagram and the superfluid fraction. At fixed total density the flow separates four phases: a thermal gas, a precondensate, a vortices phase, and a superfluid. We reproduce the non-monotonic critical temperature, with a local maximum $T_c/E_F\approx0.07$ near the crossover at $\log(k_{F,n} a_F)=0.27$. A second, high-temperature superfluid region appears on the BCS side beyond $\log(k_{F,n} a_F)\approx1$ and reaches $T_c/E_F\approx0.15$. Our crossover-peak critical temperature lies about a factor of two below the largest value measured by Murthy et al., $T_c/E_F\approx0.16$~\cite{Murthy2015}. The difference to other predictions may be real, since finite-system methods cut the flow before vortex proliferation sets in.

Treating fermions and vortices on an equal footing extends this approach to two-dimensional Bose-Fermi mixtures, where the Ginzburg-Landau paradigm breaks down at finite temperature, and to systems without a clear separation of scales, where the competition between distinct order parameters must be resolved directly. Quantum Monte Carlo methods are restricted to finite system sizes, which limits the extraction of scaling behavior in the critical regime. The vFRG gives a complementary analytic description with no such infrared constraint. Near a conformal field theory, neither the conformal symmetry alone nor the quantum fluctuations can be treated in isolation, and our combination of a real-space and a momentum-space flow captures the interplay between the two. One limitation of the present implementation is that the OPE coefficients are held fixed. This is exact for the Coulomb gas universality class studied here, since the OPE follows from the Gaussian contraction of the vertex operators and needs no input from conformal symmetry. Extending the method to other CFT universality classes would require a flowing-OPE treatment in which the coefficients participate in the RG flow.

\begin{acknowledgments}
We are especially grateful to Richard Schmidt, Nicolas Dupuis, Junru Wu, and Chenwei Lv for their invaluable insights and many illuminating discussions. We also thank Manfred Salmhofer, Pengfei Zhang, Felix Rose, Jonas von Milczewski, Friederike Ihssen, Eugen Dizer, and Ekaterina Vlasiuk for helpful discussions. Funded by the DFG (German Research Foundation) -- Project-ID 273811115 -- SFB 1225 ISOQUANT, and under Germany's Excellence Strategy EXC 2181/1 - 390900948 (the Heidelberg STRUCTURES Excellence Cluster).
\end{acknowledgments}

The data that support the findings of this study are available from the corresponding author upon reasonable request.

\appendix

\section{\label[appendix]{app:appendBVD}Particle-vortex duality}

This appendix supplements the derivation in \cref{sec:anszt} with the change of variables in the measure, the bare vortex fugacity, and the quadratic matrix of the dual action.

In the path integral, the constraint \cref{eq:consrvLaw} imposes the following change of variables in the measure.

\begin{align}
    &\int \mathcal{D}\mathbf{J} ~ \delta(\partial_{\tau}\rho + \nabla \cdot \mathbf{J})) \nonumber \\
    =& {\cal N}\int \mathcal{D}\phi \mathcal{D}\mathbf{J} ~  \delta\left(J_{x} - \left[ \partial_{y}\phi - \frac{\partial_{\tau}\partial_{x}}{\nabla^2} \delta \rho \right] \right) \nonumber \\
    &\quad \times \delta\left( J_{y} + \left[ \partial_{x}\phi + \frac{\partial_{\tau}\partial_{y}}{\nabla^2} \delta \rho \right] \right).
\end{align}

${\cal N}$ is a normalization constant originating from the path integral. In the Coulomb gauge $\nabla \cdot \mathbf{a} = 0$, the gauge field relates to the density fluctuations via $\mathbf{a} = -({\varepsilon\cdot \nabla}/{\nabla^2}) \delta \rho$.

The vortex cores, with a radius set by the healing length $\xi=(2mA_{v,k}g_k\rho_{0,k})^{-1/2}$~\cite{Dalfovo1999}, behave as impenetrable disks. In a hexagonal close packing of disks of radius $\xi$ the area per core is $2\sqrt{3}\xi^2$, so the saturation density is $1/(2\sqrt{3}\xi^2)$. Since the coupling $2y$ in \cref{eq:SineGordonAct} gives the fugacity $y$ to either sign of circulation, the total vortex density is $2y$, and the saturation limit fixes the bare value at $y=1/(4\sqrt{3}\xi^2)$.

The auxiliary vector fields $\mathbf{l}=(l_x,l_y)$ and $\mathbf{v}=(v_x,v_y)$ of \cref{eq:qAct} originate from the decomposition of the action in \cref{eq:staticVorAct}. In the vectorized field basis $\Psi=(\phi, l_x, l_y, \delta \rho, v_x, v_y)^T$, the quadratic action $S^{(2)}_q = \delta^2S_q/(\delta \Psi(-k)\delta \Psi(k))$ of \cref{eq:qAct} reads

\begin{align}
S_q^{(2)} = \begin{bmatrix}
0 & k_{x} & k_{y} & 0 & 0 & 0 \\
-k_{x} & \frac{\rho_{0}}{m} & 0 & \frac{k_{y}(i\omega)}{2m\epsilon_{k}} & 0 & 0 \\
-k_{y} & 0 & \frac{\rho_{0}}{m} & -\frac{k_{x}(i\omega)}{2m\epsilon_{k}} & 0 & 0 \\
0 & \frac{k_{y}(i\omega)}{2m\epsilon_{k}} & -\frac{k_{x}(i\omega)}{2m\epsilon_{k}} & g & {k_{x}} & {k_{y}} \\
0 & 0 & 0 & -{k_{x}} & {4m\rho_{0}} & 0 \\
0 & 0 & 0 & -{k_{y}} & 0 & {4m\rho_{0}}
\end{bmatrix}.
\end{align}

\section{\label[appendix]{app:vacsub}Vacuum subtraction in the flow equations}

With the ansatz of \cref{eq:Gammak}, the Wetterich equation (\cref{eq:wetterich}) gives the flows of $\rho_{0,k}$ and $A_{v,k}$:
\begin{align}
k\frac{d}{dk}\rho_{0,k} &= \frac{mA_{l,k}\epsilon_k^2}{2\pi E_k}(1+2n_B),\label{eq:vacA}\\
k\frac{d}{dk}A_{v,k} &= -\frac{A_{l,k}A_{v,k}k^4}{4\pi m\rho_{0,k}E_k}(1+2n_B)\nonumber\\
                     &= -\frac{2A_{v,k}}{\rho_{0,k}}\,k\frac{d}{dk}\rho_{0,k}.\label{eq:vacB}
\end{align}
The ratio of \cref{eq:vacB} to \cref{eq:vacA} gives $k\frac{d}{dk}\log A_{v,k}=-2k\frac{d}{dk}\log\rho_{0,k}$, which is \cref{eq:dAv}. Compared to \cref{eq:drho,eq:dg,eq:dAl}, each of which results from its own projection, \cref{eq:dAv} expresses the $A_{v,k}$ flow in terms of the $\rho_{0,k}$ flow; the form adopted for the $\rho_{0,k}$ equation thereby determines the $A_{v,k}$ equation.

At $g_k=0$ the potential $U_k(\rho)$ has no minimum, so the amplitude-phase form of the ansatz does not exist. The free limit is therefore taken as $g_k\to0^+$ at fixed $\rho_{0,k}$ and $T=0$, with the quasi-condensate retained. In this limit the theory is free and the couplings do not flow. With $E_k\to\sqrt{A_{l,k}/A_{v,k}}\,\epsilon_k$, \cref{eq:vacA,eq:vacB} tend to
\begin{align}
k\frac{d}{dk}\rho_{0,k} &\to \frac{m\epsilon_k}{2\pi}\sqrt{A_{l,k}A_{v,k}},\label{eq:vacCRho}\\
k\frac{d}{dk}A_{v,k} &\to -\frac{\sqrt{A_{l,k}}\,A_{v,k}^{3/2}k^2}{2\pi\rho_{0,k}}.\label{eq:vacC}
\end{align}
Both are independent of $g_k$ and $T$: a vacuum contribution produced by the ansatz, absent from the exact flow.

This contribution is removed by subtracting \cref{eq:vacCRho,eq:vacC} from \cref{eq:vacA,eq:vacB}. For $\rho_{0,k}$ this gives
\begin{align}
    k\frac{d}{dk}\rho_{0,k} &= \frac{mA_{l,k}\epsilon_k^2}{2\pi E_k}\Big(1+2n_B-\sqrt{\frac{A_{v,k}}{A_{l,k}}}\frac{E_k}{\epsilon_k}\Big),\label{eq:vacSubRho}\\
    \sqrt{\frac{A_{v,k}}{A_{l,k}}}\frac{E_k}{\epsilon_k}&=\sqrt{1+\frac{2g_kA_{v,k}\rho_{0,k}}{\epsilon_k}},\label{eq:vacD}
\end{align}
which is \cref{eq:drho}. The subtraction leaves the ratio of the two equations unchanged, so \cref{eq:dAv} holds for the subtracted flows as well. Since $A_{l,k}$ and $A_{v,k}$ carry the different dispersion renormalizations of the phase and amplitude modes, the subtracted term is the free limit \cref{eq:vacCRho} evaluated with the running couplings, $m\epsilon_k\sqrt{A_{l,k}A_{v,k}}/(2\pi)$, and equals $k^2/(4\pi)$ only for $A_{l,k}=A_{v,k}=1$.

The subtraction removes only the vacuum piece, the term $k^2\sqrt{A_{l,k}A_{v,k}}/(4\pi)$ that grows in the unsubtracted flow at large $k$. In the free limit \cref{eq:vacSubRho} vanishes at $T=0$ and reduces at finite $T$ to $k^2\sqrt{A_{l,k}A_{v,k}}\,n_B(\sqrt{A_{l,k}/A_{v,k}}\,\epsilon_k)/(2\pi)$, the thermal release rate of a free gas, so the thermal part of the flow is unchanged. For $A_{l,k}=A_{v,k}=1$ it becomes $k^2/(4\pi)\big[(\epsilon_k/E_k)(1+2n_B)-1\big]$, the flow of the total density $\rho_{\text{tot}}=\rho_0+\rho_{\text{th}}$ of \cref{app:mfBKT}.

\section{\label[appendix]{app:mfBKT}FRG interpretation of infrared divergence cancellation}

In this appendix, we revisit the cancellation of infrared divergences in the mean-field theory of an interacting Bose gas, originally demonstrated by Popov~\cite{Popov1972}, from the perspective of the Wetterich equation.

In the conventional mean-field formalism, elementary excitations are described using the Nambu spinor basis $\Psi^{\text{mf}}_{\mathbf{p}, \omega_n} = (\psi_{\mathbf{p}, \omega_n}, \psi^\dagger_{-\mathbf{p}, -\omega_n})^T$. The quadratic part of the action in \cref{eq:oriAct} takes the form:
\begin{align}
    S_\text{quad} &= \frac{1}{2}\sum_{\mathbf{p},n} (\Psi^\text{mf}_{\mathbf{p},\omega_n} )^\dagger G_{\mathbf{p},\omega_n;\text{mf}}^{-1} \Psi^\text{mf}_{\mathbf{p},\omega_n},
\end{align}
where the inverse mean-field Green's function is given by:
\begin{align}
    G^{-1}_{\mathbf{p},\omega_n;\text{mf}} &= \begin{bmatrix} 
        i\omega_n - \varepsilon_\mathbf{p} - \Sigma_\text{N} + \mu & -\Sigma_\text{A} \\
        -\Sigma_\text{A} & -i\omega_n - \varepsilon_\mathbf{p} - \Sigma_\text{N} + \mu 
    \end{bmatrix},
\end{align}
with $\varepsilon_\mathbf{p} = \mathbf{p}^2/(2m)$. Here, $\Sigma_\text{N}$ and $\Sigma_\text{A}$ denote the normal and anomalous self-energies, respectively. At the mean-field level, these are determined by the quasi-condensate density $\rho_0$ as $\Sigma_\text{N}=2g\rho_0$ and $\Sigma_\text{A}=g\rho_0$. The Hugenholtz-Pines theorem~\cite{Hugenholtz1959} imposes the condition $\mu = \Sigma_\text{N} - \Sigma_\text{A} = g\rho_0$.

However, fluctuations beyond mean-field theory introduce one-loop corrections to the self-energies, denoted by $\delta \Sigma_\text{N}$ and $\delta \Sigma_\text{A}$. Consequently, the relation for the quasi-condensate density is modified to:
\begin{align}
    \rho_0 = \frac{1}{g}\Big(\mu - (\delta \Sigma_{\text{N}} - \delta\Sigma_\text{A})\Big).\label{eq:rho0MF}
\end{align}
To compute these corrections within the FRG, we regulate the Green's function with a sharp Wilsonian infrared cutoff, $G^k_{\mathbf{p}, \omega_n;\text{mf}} = G_{\mathbf{p}, \omega_n;\text{mf}}\theta(|\mathbf{p}|-k)$. The flows of the self-energies are governed by the Wetterich equation:
\begin{subequations}
    \begin{align}
        k\partial_k\Sigma_\text{N} &= -\frac{k}{2}\text{Tr}\Big[ (G_\text{mf} V_\psi G_\text{mf} V_{\psi^\dagger} + G_\text{mf} \tilde{V}_{\psi^\dagger\psi}) \delta(|\mathbf{p}|-k) \Big],\label{eq:sigmaNMF}\\
        k\partial_k\Sigma_\text{A} &= -\frac{k}{2}\text{Tr}\Big[ (G_\text{mf} V_\psi G_\text{mf} V_{\psi} + 2G_\text{mf} V_{\psi \psi}) \delta(|\mathbf{p}|-k) \Big].
    \end{align}
\end{subequations}
In deriving these expressions, we utilized the identity $\theta^{n-1}(x)\partial_x \theta(x) = \frac{1}{n}\delta(x)$, which arises from regularizing the product of step functions.

The vertex matrices $V_\psi$, $V_{\psi^\dagger}$, $V_{\psi\psi}$, and $V_{\psi^\dagger\psi}$ are defined via the expansion of the interaction term in the Nambu basis:
\begin{align}
    \Gamma_\text{int}^{(2)} &= V_\psi \psi + V_{\psi^\dagger} \psi^\dagger + V_{\psi\psi} \psi\psi + V_{\psi^\dagger\psi^\dagger} \psi^\dagger\psi^\dagger + V_{\psi^\dagger\psi} \psi^\dagger\psi \nonumber \\
    &= 2g\sqrt{\rho_0}\psi \begin{bmatrix} 1 & 0 \\ 1 & 1 \end{bmatrix} 
     + 2g\sqrt{\rho_0}\psi^\dagger \begin{bmatrix} 1 & 1 \\ 0 & 1 \end{bmatrix} 
     + g\psi\psi \begin{bmatrix} 0 & 0 \\ 1 & 0 \end{bmatrix} \nonumber \\
    &\quad + g\psi^\dagger\psi^\dagger \begin{bmatrix} 0 & 1 \\ 0 & 0 \end{bmatrix} 
     + 2g\psi^\dagger\psi \begin{bmatrix} 1 & 0 \\ 0 & 1 \end{bmatrix}.\label{eq:mfVint}
\end{align}
The normal ordering of the interaction $g\psi^\dagger\psi^\dagger\psi\psi$ replaces the vertex $V_{\psi^\dagger\psi}$ in the trace of \cref{eq:sigmaNMF} by the Hartree-Fock adjusted vertex $\tilde{V}_{\psi^\dagger\psi} = \text{diag}(4g, 0)$.

Integrating the flow equations from the ultraviolet cutoff $\Lambda$ down to $k_0$, we obtain the one-loop correction to the self-energy difference:
\begin{align}
    &\delta\Sigma_\text{A} - \delta\Sigma_\text{N}\nonumber\\ =& -g \int_{k_0}^\Lambda \frac{k dk}{2\pi} \left[ \frac{2\varepsilon_k + \mu}{2E_{k;\text{mf}}} \coth\left(\frac{\beta E_{k;\text{mf}}}{2}\right) - 1 \right],\label{eq:deltaSigmaMF}
\end{align}
where $\varepsilon_k = k^2/(2m)$ and $E_{k;\text{mf}} = \sqrt{\varepsilon_k(\varepsilon_k + 2\mu)}$ is the Bogoliubov dispersion. In deriving this expression, we have approximated $g\rho_0 \approx \mu$ inside the loop integral, consistent with the lowest-order iteration of \cref{eq:rho0MF}.

Simultaneously, the thermal population of the quasi-condensate is given by the standard integral:
\begin{align}
    \rho_{\text{th}} = \int_{k_0}^\Lambda \frac{k dk}{2\pi} \left[ \frac{\varepsilon_k + \mu}{2E_{k;\text{mf}}} \coth\left(\frac{\beta E_{k;\text{mf}}}{2}\right) - \frac{1}{2} \right].
\end{align}
We now calculate the total particle density $\rho_\text{tot} = \rho_0 + \rho_\text{th}$ by substituting the corrected quasi-condensate density from \cref{eq:rho0MF}. Inserting \cref{eq:deltaSigmaMF} into the expression, we find:
\begin{align}
    \rho_\text{tot} &= \frac{\mu}{g} - \frac{1}{g}(\delta\Sigma_\text{N} - \delta\Sigma_\text{A}) + \rho_\text{th} \nonumber \\
    &= \frac{\mu}{g} - \int_{k_0}^\Lambda \frac{k dk}{2\pi} \left[ \frac{2\varepsilon_k + \mu}{2E_{k;\text{mf}}} \coth\left(\frac{\beta E_{k;\text{mf}}}{2}\right) - 1 \right] \nonumber \\
    &\quad + \int_{k_0}^\Lambda \frac{k dk}{2\pi} \left[ \frac{\varepsilon_k + \mu}{2E_{k;\text{mf}}} \coth\left(\frac{\beta E_{k;\text{mf}}}{2}\right) - \frac{1}{2} \right].
\end{align}
In the infrared limit ($k \to 0$), the dominant contribution to the integrands arises from the term proportional to $\mu/E_{k;\text{mf}}$ multiplied by the thermal factor $\sim 1/(\beta E_{k;\text{mf}})$, which scales as $1/k^2$. This singularity would lead to a logarithmic infrared divergence ($\int dk/k \sim \ln k$). Combining the integrands in the equation above, we find that the $\mu$-dependent terms cancel exactly:
\begin{align}
    -\frac{2\varepsilon_k + \mu}{2E_{k;\text{mf}}} + \frac{\varepsilon_k + \mu}{2E_{k;\text{mf}}} = -\frac{\varepsilon_k}{2E_{k;\text{mf}}}.
\end{align}
The remaining term scales as $\varepsilon_k/E_k^2 \sim 1$ (constant) at small $k$, which renders the integral finite. Separating the vacuum and thermal contributions, the total density becomes:
\begin{align}
    \rho_\text{tot} &= \frac{\mu}{g} + \int_{k_0}^\Lambda \frac{k dk}{2\pi} \left( \frac{1}{2} - \frac{\varepsilon_k}{2E_{k;\text{mf}}} \right) \nonumber \\
    &\quad - \int_{k_0}^\Lambda \frac{k dk}{2\pi} \frac{\varepsilon_k}{E_{k;\text{mf}}} n_B(E_{k;\text{mf}}).
\end{align}
The first integral represents the vacuum fluctuation correction, which renormalizes the coupling constant $g$ into the two-body T-matrix $t(-2\mu)$~\cite{Schick1971}. The final finite expression for the equation of state is:
\begin{align}
    \rho_\text{tot} &= \frac{\mu}{t(-2\mu)} - \frac{m\mu}{4\pi}(1-\ln 2) \nonumber \\
    &\quad - \int_{k_0}^\Lambda \frac{k dk}{2\pi} \frac{\varepsilon_k n_B(E_{k;\text{mf}})}{E_{k;\text{mf}}},
\end{align}
where the T-matrix is defined via $t^{-1}(E) = g^{-1} - \int^\Lambda \frac{k dk}{2\pi} (E - 2\varepsilon_k)^{-1}$. This result confirms that the logarithmic infrared divergences inherent to the separate mean-field densities cancel in the physical total density.

\section{\label[appendix]{app:singleBoson}Single boson propagators}

To analyze the normal and anomalous propagators of $\psi$, we substitute the parametrization $\psi(x_0) = \sqrt{\rho(x_0)}\exp(i\theta(x_0))$ into the path integral defined by \cref{eq:rhoJact}. Integrating out the smooth component $\theta_w$, following the procedure of \cref{sec:anszt}, yields a modified continuity equation with a source term:
\begin{align}
\partial_{\tau}\delta \rho + \nabla \cdot\mathbf{J} =  \delta^3(x-x_0).\label{eq:singBosConsrvLaw}
\end{align}
Defining the vector field $v = (J_x, J_y, \delta \rho)^T$, we decompose the solution to \cref{eq:singBosConsrvLaw} into $v=v_i+v_0$. Here, $v_i$ satisfies the source equation ($\nabla_\text{3D} \cdot v_i = \text{RHS of \cref{eq:singBosConsrvLaw}}$), while $v_0$ satisfies the homogeneous condition $\nabla_\text{3D}\cdot v_0= 0$. The Helmholtz decomposition of \cref{eq:Helmholtz} then applies to $v_0$. Neglecting contributions from the vortex phase $\theta_v$ and integrating over $\theta_w$, the action in \cref{eq:rhoJact} takes the following quadratic form:
\begin{align}
&\eqref{eq:rhoJact}\nonumber\\
    =&\frac{1}{2}\int d\tau  d\br^2 ~v^T\cdot\begin{pmatrix}
    \frac{m}{A_{l,k}\rho_{0,k}}&0&0\\
    0&\frac{m}{A_{l,k}\rho_{0,k}}&0\\
    0&0& g-\frac{\nabla^2/(4m)}{A_{v,k}\rho_{0,k}}
    \end{pmatrix}\cdot v\nonumber\\
    \equiv&\frac{1}{2}\int d\tau  d\br^2 ~(v_i^T + v_0^T)\cdot \mathcal{M}\cdot (v_i+v_0).\label{eq:singBosQuadAct}
\end{align}
To decouple the particular solution $v_i$ from the homogeneous solution $v_0$ in \cref{eq:singBosQuadAct}, we impose the constraint ${\cal M}\cdot v_i \propto \nabla_\text{3D} f$, where $f$ is a scalar potential. Combining this ansatz with \cref{eq:singBosConsrvLaw}, we obtain the unique Fourier-space solution for $v_i$:
\begin{align}
    \left\{\begin{aligned}
        &\delta\rho^i(z,k) =\frac{ -{\frac{A_{v,k}}{A_{l,k}}}z\mathrm{e}^{z\tau_0-ik\cdot\br_0}}{\frac{A_{v,k}}{A_{l,k}}z^2-\epsilon_k(\epsilon_k+2g\rho_{0,k}A_{v,k})},\\
        &J^i_x(z,k) = \frac{ {\frac{ik_x}{2m}}(\epsilon_k+2g\rho_{0,k}A_{v,k})\mathrm{e}^{z\tau_0-ik\cdot\br_0}}{\frac{A_{v,k}}{A_{l,k}}z^2-\epsilon_k(\epsilon_k+2g\rho_{0,k}A_{v,k})},\\
        &J^i_y(z,k) = \frac{ {\frac{ik_y}{2m}}(\epsilon_k+2g\rho_{0,k}A_{v,k})\mathrm{e}^{z\tau_0-ik\cdot\br_0}}{\frac{A_{v,k}}{A_{l,k}}z^2-\epsilon_k(\epsilon_k+2g\rho_{0,k}A_{v,k})}.
    \end{aligned}\right.\label{eq:SingBossol}
\end{align}
In this and the following expressions $z=i\omega_n$ denotes the bosonic Matsubara frequency.
Inserting \cref{eq:SingBossol} back into \cref{eq:singBosQuadAct} yields:
\begin{align}
    \eqref{eq:singBosQuadAct} =& {\frac{1}{2}}\int d\tau d\br^2~v_0^T\cdot \mathcal{M} \cdot v_0 - {\frac{A_{l,k}^{-1}}{4\rho_{0,k}}}\sum_{n}\int \frac{d\mathbf{k}^2}{(2\pi)^2}\nonumber\\
    &\times  \frac{\epsilon_k+ 2 g A_{v,k}\rho_{0,k}}{{\frac{A_{v,k}}{A_{l,k}}}(i\omega_n)^2-\epsilon_k(\epsilon_k+2 gA_{v,k}\rho_{0,k})},\label{eq:singBoscorr}
\end{align}
where the second term represents the correction arising from the insertion of $\exp(i \theta)$. Using \cref{eq:singBoscorr} and parametrizing the scale as $k=\xi\mathrm{e}^{-l}$, we derive the flow equation for the order parameter magnitude $|\langle \psi\rangle|$:
\begin{align}
    \partial_l\log(|\langle \psi \rangle|)= &\partial_l\log\left( \sqrt{\rho_{0,k}}\right)\nonumber\\&-\frac{m}{4\pi \rho_{0,k}A_{l,k}}E_k\,n_B(E_k).
\end{align}
This flow equation demonstrates that at any finite temperature, in the limit $l\to \infty$, the order parameter $|\psi|$ flows to zero, consistent with the Mermin-Wagner-Hohenberg theorem. The derivation is general and uses the boson mass $m$; when the dispersion is renormalized, as for the Cooper pairs on the BCS side, the mass is to be taken as $Z_m m$ (\cref{app:p2}).

We now extend \cref{eq:singBosConsrvLaw} to calculate the correlation functions. The generalized continuity equation with point sources reads:
\begin{align}
    \partial_\tau \rho +\nabla\cdot \mathbf{J}=&\sum_i n_i\delta^3(x-x_i)\equiv S(x),
\end{align}
where $n_i=1$ corresponds to a $\psi$ insertion and $n_i=-1$ to a $\psi^\dagger$ insertion.

The Green's function $G_{\psi\psi^\dagger} = - \langle \psi(x_1)\psi^\dagger(x_2)\rangle + |\psi|^2$ is then given by:
\begin{align}
        G_{\psi\psi^\dagger} =& -\rho_{0,k}\Bigg(1+\frac{\delta\rho^i_1(x_2)+\delta\rho^i_2(x_1)}{2\rho_{0,k}}\nonumber\\
        &+\frac{\langle\delta\rho^0\delta\rho^0\rangle_0}{4\rho_{0,k}^2}\Bigg)\ee^{F_{\psi\psi^\dagger}(x_1-x_2)}+\rho_{0,k},\label{eq:singBosAppGpsi}
    \end{align}
with the auxiliary functions defined as:
    \begin{subequations}
        \begin{align}
    &\begin{aligned}
        F_{\psi\psi^\dagger}(x)=&{\frac{A_{l,k}^{-1}}{4\rho_{0,k}}}\sum_{n}\int \frac{d\mathbf{k}^2}{(2\pi)^2} \\
        &\frac{(\epsilon_k+ 2 g A_{v,k}\rho_{0,k})(2-2\cosh({z\tau-i\mathbf{k}\cdot\br}))}{{\frac{A_{v,k}}{A_{l,k}}}(i\omega_n)^2-\epsilon_k(\epsilon_k+2 gA_{v,k}\rho_{0,k})},
    \end{aligned}\\
    &\begin{aligned}
        \delta\rho^i_{1/2}(x_{2/1}) =& \sum_{n}\int \frac{d\mathbf{k}^2}{(2\pi)^2}\mathrm{e}^{\pm(i\omega_n(\tau_1-\tau_2)-ik\cdot(\br_1-\br_2))}\\
        &\frac{ \mp{\frac{A_{v,k}}{A_{l,k}}}(i\omega_n)}{\frac{A_{v,k}}{A_{l,k}}(i\omega_n)^2-\epsilon_k(\epsilon_k+2g\rho_{0,k}A_{v,k})},
    \end{aligned}\\
    &\begin{aligned}
        \langle\delta\rho^0\delta\rho^0\rangle_0 = -&\sum_{n}\int \frac{d\mathbf{k}^2}{(2\pi)^2}\mathrm{e}^{ik\cdot(\br_1-\br_2)-i\omega_n(\tau_1-\tau_2)}\\
        &\times \frac{2 A_{v,k}\rho_{0,k}\epsilon_k}{\frac{A_{v,k}}{A_{l,k}}z^2-\epsilon_k(\epsilon_k+2 gA_{v,k}\rho_{0,k})},
    \end{aligned}
\end{align}
    \end{subequations}
Here, $\delta \rho^0$ denotes the density component of the homogeneous solution $v_0$, while $\delta\rho^i_1(x_2)$ represents the particular solution evaluated at $x_2$ arising from a source at $x_1$. In the limit $|F_{\psi\psi^\dagger}(x)|\ll1$, \cref{eq:singBosAppGpsi} reduces to the mean-field result:
\begin{align}
    G_{\psi\psi^\dagger}(z,k)= \frac{\frac{A_{v,k}}{A_{l,k}}(z+g \rho_{0,k})+\frac{A_{v,k}+A^{-1}_{l,k}}{2}\epsilon_k}{\frac{A_{v,k}}{A_{l,k}}z^2-\epsilon_k(\epsilon_k+2gA_{v,k}\rho_{0,k})}.
\end{align}

Similarly, the anomalous Green's function $G_{\psi\psi} = -\langle \psi(x_1)\psi(x_2)\rangle+\psi^2$ is given by:
\begin{align}
    G_{\psi\psi}=-\rho_{0,k}\Bigg(1+ \frac{\langle\delta\rho^0\delta\rho^0\rangle_0}{4\rho_{0,k}^2}\Bigg)\ee^{F_{\psi\psi}}+\rho_{0,k}\label{eq:singBosAppGpsipsi}
\end{align}
with $F_{\psi\psi}$ defined as:
\begin{align}
    \begin{aligned}
        F_{\psi\psi}(x)=&{\frac{A_{l,k}^{-1}}{4\rho_{0,k}}}\sum_{n}\int \frac{d\mathbf{k}^2}{(2\pi)^2} \\
        &\frac{(\epsilon_k+ 2 g A_{v,k}\rho_{0,k})(2+2\cosh({i\omega_n\tau-i\mathbf{k}\cdot\br}))}{{\frac{A_{v,k}}{A_{l,k}}}(i\omega_n)^2-\epsilon_k(\epsilon_k+2 gA_{v,k}\rho_{0,k})}.
    \end{aligned}
\end{align}
In the limit $|F_{\psi\psi}(x)|\ll1$, \cref{eq:singBosAppGpsipsi} reduces again to the mean-field result:
\begin{align}
    G_{\psi\psi}(z,k)= -\frac{\frac{A_{v,k}}{A_{l,k}}g \rho_{0,k} +\frac{A_{l,k}^{-1}-A_{v,k}}{2}\epsilon_k}{\frac{A_{v,k}}{A_{l,k}}z^2-\epsilon_k(\epsilon_k+2gA_{v,k}\rho_{0,k})}.
\end{align}

\section{Derivation of the real space FRG\label[appendix]{app:appRigidBall}}

In this appendix, we derive FRG flow equations for the composite operators using the Wetterich equation combined with the fixed OPE.

\subsection{Wetterich equation for composite operators}

We define the vertex operators for the free boson as $O_\alpha$. The original scale-dependent $W_k$ is defined by introducing sources $J$ for the field $\tilde{\phi}$ and sources $\epsilon_\alpha$ for the composite operators $O_\alpha$:
\begin{align}
W_{k}[J,\epsilon] =& \log \Bigg[ \int \mathcal{D}\tilde{\phi} \exp\Bigg( \int d\br^2 \Big[-\frac{1}{2}(\nabla \tilde{\phi})^2 - g_{\alpha} O_{\alpha}[\tilde{\phi}] \nonumber \\
&- \frac{1}{2}\tilde{\phi} \cdot R_{k} \cdot \tilde{\phi} + J \cdot \tilde{\phi} + \epsilon_{\alpha} O_{\alpha}[\tilde{\phi}]\Big] \Bigg) \Bigg].
\end{align}

We first perform a Legendre transformation with respect to the composite source $\epsilon_{\alpha}$:
\begin{align}
    v_{\alpha} &= \langle O_{\alpha} \rangle = \frac{\delta W_{k}[J,\epsilon]}{\delta\epsilon_{\alpha}}, \\
    \widetilde{W}_{k}[J,v] &= \sup_{\epsilon} \left[ -v_{\alpha} \epsilon_{\alpha} + W_{k}[J,\epsilon] \right].
\end{align}
The conjugate relation implies:

\begin{equation}
    \frac{\delta \widetilde{W}_{k}[J,v]}{\delta v_{\alpha}} = -\epsilon_{\alpha}.
\end{equation}

Next, we perform the standard Legendre transformation with respect to the source $J$:
\begin{align}
    \varphi &= \langle \tilde{\phi}\rangle = \frac{\delta \widetilde{W}_{k}}{\delta J_{k}}\bigg|_{v} = \frac{\delta {W}_{k}}{\delta J_{k}}\bigg|_{\epsilon}, \\
    \Gamma_k[\varphi,v] &= \sup_{J} \left[ \varphi J_{k} - \widetilde{W}_{k}[J,v] - \frac{1}{2}\varphi \cdot R_{k}\cdot \varphi \right].
\end{align}
The equations of state are given by:
\begin{align}
    \frac{\delta \Gamma_k}{\delta \varphi} &= J_k - R_k \varphi, \\
    \frac{\delta \Gamma_k}{\delta v_\alpha} &= \epsilon_\alpha.
\end{align}
The flow of the effective average action $\Gamma_k$ is governed by the Wetterich equation. By relating the variations of $\Gamma_k$ to the variations of $W_k$, one obtains the generalized flow equation:

\begin{equation}
    k\partial_{k}\Gamma_{k} = \frac{1}{2}\text{Tr}\left[ \left(\frac{\delta^2 W_{k}}{\delta J \delta J}\right) k\partial_{k}R_{k} \right].
\end{equation}

Using the identity for the second functional derivatives, we can express the propagator in terms of $\Gamma_k$:
\begin{align}
    \frac{\delta^2 W_k}{\delta J \delta J} =& \left( \Gamma_k^{(2)} + R_k \right)^{-1} \nonumber \\
    &+ (\Gamma_k^{(2)} + R_k)^{-1} \mathcal{V}_{\alpha} \left( \frac{\delta^2 W_k}{\delta \epsilon_\alpha \delta \epsilon_\beta} \right) \mathcal{V}_{\beta}^T (\Gamma_k^{(2)} + R_k)^{-1},
\end{align}
where $\Gamma_k^{(2)} = \frac{\delta^2 \Gamma_k}{\delta \varphi \delta \varphi}$ and the vertex term is $\mathcal{V}_{\alpha} = \frac{\delta^2 \Gamma_k}{\delta \varphi \delta v_\alpha}$.
Substituting this back, the Wetterich equation takes the form:
\begin{align}
    &k\partial_{k}\Gamma_{k} \nonumber \\=& \frac{1}{2}\text{Tr}\Bigg[  k\partial_{k}R_{k} \Bigg( (\Gamma^{(2)}+R_{k})^{-1} \nonumber \\
    & + (\Gamma^{(2)}+R_{k})^{-1} \frac{\delta^2\Gamma_{k}}{\delta \varphi \delta v_{\alpha}} \frac{\delta^2 W_{k}}{\delta\epsilon_{\alpha}\delta\epsilon_{\beta}} \frac{\delta^2\Gamma_{k}}{\delta \varphi \delta v_{\beta}} (\Gamma^{(2)}+R_{k})^{-1} \Bigg) \Bigg].
\end{align}

\subsection{Ansatz for the Sine-Gordon model}

For the sine-Gordon model (bosonized representation), we choose the vertex operators to be exponentials of the field:

\begin{equation}
    O_{n} = \exp(in\tilde{\phi}), \quad \text{for} \quad n \in \mathbb{Z} \setminus \{0\}.
\end{equation}

Based on the structure of the theory, we propose the following ansatz for the effective action to be linear in the composite field expectation values $v_n$:

\begin{equation}
    \Gamma_{k}[\varphi, v] = \int d\br^2 \left[ \frac{K}{2}(\nabla \varphi)^2 + \sum_{n} g_{n} v_{n} \exp(in\varphi) \right].
\end{equation}

Using the properties of 1PI vertices, specifically $\frac{\delta^{l+1}\Gamma_{k}}{\delta v_{n}\delta \varphi^l} = (in)^l g_{n}$, the Wetterich equation can be expanded. The flow equations for the couplings $g_n$ and the stiffness $K$ are extracted by projecting onto the corresponding functional forms:
\begin{align}
    k\partial_{k}g_{n} =& \frac{n^2}{2} g_{n} \big(k\partial_kG^0_{k} (\mathbf{x},\mathbf{x})\big) \nonumber \\
    &+ \sum_{l \neq 0,n} \frac{l(n-l)}{2} g_{l}g_{n-l} \text{Tr}\Big[ (k\partial_{k}G^0_{k}) f_{l, n-l}^n \Big],
\end{align}
and for the kinetic term:

\begin{equation}
    k\partial_{k} \frac{K}{2} = \sum_{l>0} l^4 g_{l}g_{-l} \text{Tr}\left[ \frac{1}{2}(x-y)^2 (k\partial_{k}G^0_{k}) f_{l,-l}^0 \right],
\end{equation}

where $G^0_k = (\Gamma_k^{(2)}[\varphi=0,v=0] + R_k)^{-1}$ is the regularized propagator.

\subsection{Final flow equations with multiple angular momentum vortices}

We employ a fixed OPE relation derived from the Wick contraction of exponential operators:

\begin{equation}
    f_{n,m}^l(z) = \exp\left(-mn G^0_{k}(z)\right) \delta_{l,m+n}.
\end{equation}

The OPE coefficient above is fixed by the Gaussian contraction and is therefore specific to the Coulomb-gas universality class. For a general CFT the coefficients are not determined by the Wick contraction. We therefore carry them as the independent couplings $g_n$ introduced in the ansatz for $\Gamma_k[\varphi,v]$, with the fixed form above recovered as the Coulomb-gas special case.

Defining the dimensionless renormalized couplings $\tilde{g}_n$:

\begin{equation}
    \tilde{g}_{l} = g_{l} \xi^2 \left( k\xi \right)^{l^2/(4\pi K)-2},
\end{equation}

and parametrizing the scale as $k = \Lambda \ee^{-l}$, we obtain the final flow equations
\begin{align}
    \partial_{l}\tilde{g}_{n} &= \left( 2 - \frac{n^2}{4\pi K} \right)\tilde{g}_{n} - \sum_{m \neq 0,n} \frac{\pi \tilde{g}_{m}\tilde{g}_{n-m}}{(1+(k\xi)^2)^{\frac{m(m-n)}{4\pi K}}}, \\
    \partial_{l}K &= \pi \sum_{m>0} m^2 \frac{\tilde{g}_{m}\tilde{g}_{-m}}{(1+(k\xi)^2)^{m^2/(4\pi K)}}.
\end{align}

\section{\label[appendix]{app:Zrenorm}Field strength renormalization}

\cref{eq:dselfEng} describes the correction to the field strength renormalization $Z_d$ of the Cooper pair field $d$. Using a Wilsonian infrared regulator for the quantum sector of the action simplifies the field strength renormalization. Incorporating $Z_d$, the effective action for the thermal Cooper pairs becomes:
\begin{align}
\Gamma_k = \int_x&\frac{1}{Z_d} d^\dagger\Bigg[\partial_\tau-2\mu_F+\epsilon_b- \frac{\nabla^2}{4m_F}\Bigg]d + \frac{g}{Z^2_d} |d|^4\nonumber\\
&+\sum_{\sigma=\uparrow,\downarrow} \psi_\sigma^\dagger \Bigg[\partial_\tau-\mu_F- \frac{\nabla^2}{2m_F}\Bigg]\psi_\sigma\nonumber\\
&+\frac{h}{\sqrt{Z_d}}(d^\dagger \psi_\downarrow\psi_\uparrow+\text{h.c.}).
\end{align}
Based on this modified action, the flow equations for $\epsilon_b$, $Z_d$, $g$, and $h$ are given by:
\begin{subequations}
\begin{align}
&k\frac{d}{dk}\frac{\epsilon_b}{Z_d} = \frac{h^2}{Z_d}\sum_i \frac{m}{2\pi}\frac{1-2n_{F,i}^{\text{th}}}{1-2\theta(\epsilon_{k_i}-\mu_F)},\\
&k\frac{d}{dk}\frac{1}{Z_d}=-\frac{h^2}{Z_d}\sum_i\frac{m}{4\pi}\frac{1-2n_{F,i}^{\text{th}}}{|\epsilon_{k_i}-\mu_F|},\\
&k\frac{d}{dk}\frac{g}{Z_d^2}=\frac{h^4}{Z_d^2}\sum_i \frac{m}{2\pi}\frac{2n_{F,i}^{\text{th}}-1-2\beta\partial_\beta n_{F,i}^{\text{th}}}{(\epsilon_{k_i}-\mu_F)|\epsilon_{k_i}-\mu_F|},\\
&k\frac{d}{dk}\frac{h}{\sqrt{Z_d}}=0,
\end{align}
\end{subequations}
where $\epsilon_{k_i}$ is defined as in \cref{sec:BCS}, and $n_{F,i}^{\text{th}}=1/(\exp(\beta\epsilon_{k_i})+1)$ denotes the Fermi distribution function of the uncondensed (thermal) Cooper pairs, in contrast to the $n_{F,i}$ of \cref{sec:BCS}, which is evaluated with the Bogoliubov energy $E^f_{k_i}$.

Correspondingly, the vFRG action undergoes the following modification:
\begin{align}
\Gamma_k =& \int dx\Bigg[\frac{Z_dA_{l,k}\rho}{2m}\mathbf{l}^2 + i\mathbf{l}\cdot \left(Z_d\nabla\phi+\partial_\tau \frac{\varepsilon\cdot\nabla}{\nabla^2} \delta \rho\right) \nonumber\\
& +2mZ_dA_{v,k}\rho\mathbf{v}^2 + i\mathbf{v}\cdot \nabla\delta \rho +\frac{g_k}{2Z_d^2}(\rho-Z_d\rho_{0,k})^2 \nonumber\\
&+\frac{1}{2}\Psi^\dagger R_k \Psi +\sum_{\sigma=\uparrow,\downarrow} \psi_\sigma^\dagger \left(\partial_\tau-\mu_F- \frac{\nabla^2}{2m_F}\right)\psi_\sigma\nonumber\\
&+\frac{h}{\sqrt{Z_d}}(d^\dagger \psi_\downarrow\psi_\uparrow+\text{h.c.}) \Bigg] +\int d^2\mathbf{r}~2y_k\cos(2\pi \beta\phi(\mathbf{r})).
\end{align}
The resulting flow equations are derived as:
\begin{subequations}
\begin{align}
&k{\frac{d}{dk}}\log(Z_d)\equiv k\frac{d\eta_k}{dk}=\text{R.H.S. of }\cref{eq:dZFersf},\\
&k{\frac{d}{dk}}\rho_{0,k}=\cref{eq:drho}+\cref{eq:debFersf}- k\frac{d\eta_k}{dk}\rho_{0,k},\\
&k{\frac{d}{dk}}g_k = \cref{eq:dg} + \cref{eq:dgFersf}+2k{\frac{d\eta_k}{dk}}g_k,\\
&k{\frac{d}{dk}}A^{-1}_{l,k}= \cref{eq:dAlp}+ k\frac{d\eta_k}{dk}A^{-1}_{l,k},\\
&k{\frac{d}{dk}}A_{v,k}= \cref{eq:dAv}- k\frac{d\eta_k}{dk}A_{v,k},\\
&k{\frac{d}{dk}}\tilde{y}_k= \cref{eq:dykp},\\
&k{\frac{d}{dk}}h = \frac{h}{2}k\frac{d\eta_k}{dk}.
\end{align}
\end{subequations}

\section{Second-order momentum corrections in the fermion sector}
\label[appendix]{app:p2}

We treat the $p^2$ correction of the fermion bubble in two parts, first for the uncondensed bosons and then for the condensed bosons.

In the thermal phase the Cooper pairs are uncondensed. The inverse dimer propagator, expanded to second order in the external momentum at fixed frequency, is
\begin{align}
G_d^{-1}(p,i\omega_n)=i\omega_n-\frac{p^2}{4m_FZ_m}.
\end{align}
The fermion bubble corrects it by the self-energy insertion
\begin{align}
d\Sigma_d(p,i\omega_n)=dZ_d\left(i\omega_n-\frac{p^2}{4m_F}\right)-d\Sigma_d^{(2)}\frac{p^2}{4m_F},
\end{align}
with $dZ_d$ the field-strength renormalization (\cref{app:Zrenorm}) and $d\Sigma_d^{(2)}$ the $p^2$ coefficient, so that
\begin{align}
G_d^{-1}-d\Sigma_d\approx(1-dZ_d)\left(i\omega_n-\frac{p^2/(4m_F)}{Z_m+dZ_m}\right).
\end{align}
Matching the $p^2$ coefficients gives the Cooper-pair mass renormalization $Z_m$. In the uncondensed case $\Delta_k=0$ the anomalous fermion propagator $G_a^F$ vanishes, and the coefficient is
\begin{subequations}\label{eq:dSigmad2uncond}
\begin{align}
\frac{d\Sigma_d^{(2)}}{d\ell}&=\sum_{i=p,h}q_i\tilde D_{nn}-\frac{dZ_d}{d\ell},\\
\tilde D_{nn}&=4m_F\,T\sum_z\left(\frac{\tilde A_2}{\tilde Y^2}+\frac{\tilde A_3}{\tilde Y^3}\right).
\end{align}
\end{subequations}
with $\tilde A_2=-(3k^2+2m_F\xi_k)/(8m_F^2)$, $\tilde A_3=-k^2\xi_k^2/(2m_F^2)$, $\tilde Y=z^2-\xi_k^2$, and $\xi_k=k^2/(2m_F)-\mu_F$. The shell measure is $q_i=h^2|k_i^2-k_F^2|/(2\pi)$, with the particle and hole shell momenta $k_i$ of \cref{eq:GferReg}, and $dZ_d$ is the field-strength renormalization (\cref{eq:dZFersf}). The Matsubara sum is left explicit.

In the superfluid phase the bosons are condensed, and the fermion bubble splits into a normal and an anomalous part. The bubble $G_n^F\,G_n^F$ of two normal fermion propagators gives the normal dimer self-energy. The bubble $G_a^F\,G_a^F$ of two anomalous fermion propagators gives the anomalous dimer self-energy. Here $G_n^F$ and $G_a^F$ are the normal and anomalous components of the fermion Nambu propagator. The phase and density fluctuations have curvatures set by $A_{l,k}$ and $A_{v,k}^{-1}$, and $Z_m$ corrects both. In the linear approximation of the single-boson propagator (\cref{app:singleBoson}), the normal dimer self-energy carries the dispersion curvature $(A_{l,k}+A_{v,k}^{-1})p^2/(4Z_m m)$, with $m=2m_F$. The anomalous dimer self-energy carries $(A_{l,k}-A_{v,k}^{-1})p^2/(4Z_m m)$. Both curvatures are invariant under the rescaling
\begin{subequations}
\begin{align}
Z_m&\to\lambda Z_m,\\
A_{l,k}&\to\lambda A_{l,k},\\
A_{v,k}&\to A_{v,k}/\lambda,
\end{align}
\end{subequations}
so the phase dispersion depends only on the invariant ratio $A_{l,k}/Z_m$. We fix the redundancy by assigning only the precondensation dispersion-curvature corrections to $Z_m$. The superfluid-phase corrections renormalize $A_{l,k}$ and $A_{v,k}$.

The $p^2$ coefficient follows from the fermion Nambu components
\begin{subequations}
\begin{align}
G_n^F(k,z)&=\frac{z+\xi_k}{z^2-E_k^2},\\
G_a^F(k,z)&=\frac{\Delta_k}{z^2-E_k^2},
\end{align}
\end{subequations}
with $E_k^2=\xi_k^2+\Delta_k^2$ and $\Delta_k=h|\langle d\rangle|$. Here $z$ is the fermionic Matsubara frequency, $k$ the fermion loop momentum, and $p$ the external dimer momentum. The two fermion lines of the bubble carry momenta $k\pm p/2$, so their single-particle energies expand as $\xi_{1,2}=\xi_k+p^2/(8m_F)\pm(\mathbf{k}\cdot\mathbf{p})/(2m_F)$, and the angle average gives $\langle(\mathbf{k}\cdot\mathbf{p})^2\rangle=k^2p^2/2$. Expanding to order $p^2$ before the Matsubara sum, with $Y=z^2-E_k^2$ and $[\cdot]_{p^2}$ the $p^2$ coefficient, gives
\begin{subequations}
\begin{align}
[G_n^F\,G_n^F]_{p^2}&=\frac{A_2}{Y^2}+\frac{A_3}{Y^3}+\frac{A_4}{Y^4},\\
[G_a^F\,G_a^F]_{p^2}&=\frac{B_3}{Y^3}+\frac{B_4}{Y^4},
\end{align}
\end{subequations}
where
\begin{subequations}
\begin{align}
A_2&=-\frac{3k^2+2m_F\xi_k}{8m_F^2},\\
A_3&=-\frac{k^2(E_k^2+\xi_k^2)+2m_F\xi_k\Delta_k^2}{4m_F^2},\\
A_4&=-\frac{k^2\xi_k^2\Delta_k^2}{2m_F^2},\\
B_3&=\frac{\Delta_k^2(k^2+2m_F\xi_k)}{4m_F^2},\\
B_4&=\frac{k^2\xi_k^2\Delta_k^2}{2m_F^2}.
\end{align}
\end{subequations}
The normal and anomalous contributions to the coefficient of $p^2/(4m_F)$ are $D_{nn}=4m_F\,T\sum_z[G_n^F\,G_n^F]_{p^2}$ and $D_{aa}=4m_F\,T\sum_z[G_a^F\,G_a^F]_{p^2}$, with the Matsubara sum left explicit. Their sum renormalizes the phase stiffness and their difference the amplitude coefficient,
\begin{subequations}\label{eq:dAlAvp2}
\begin{align}
\frac{dA_{l,k}}{d\ell}&=-\sum_{i=p,h}q_i\left(D_{nn}+D_{aa}\right),\\
\frac{dA_{v,k}^{-1}}{d\ell}&=-\sum_{i=p,h}q_i\left(D_{nn}-D_{aa}\right).
\end{align}
\end{subequations}
where $\ell=\ln(\Lambda/k)$ and $D_{nn},D_{aa}$ are evaluated at $k=k_i$. In the sum the $\Delta_k^2$ terms cancel, since $A_3+B_3=-k^2\xi_k^2/(2m_F^2)$ and $A_4+B_4=0$, so the phase channel takes the uncondensed form with $E_k^2=\xi_k^2+\Delta_k^2$. In the thermal limit $\Delta_k=0$ the anomalous part vanishes, and the normal contribution reduces to the $Z_m$ correction above.

The correction acts on the dimer propagator only; $m_F$, $k_F$ and $\mu_F$ are not renormalized. Its effect on the transition temperature is shown in \cref{fig:bcsKTphase}~(c). With $Z_m$ the BKT boundary peaks at $T_c\approx0.07\,E_F$ near $\log(k_{F,n}a_F)=0.27$. Beyond $\log(k_{F,n}a_F)\approx1$ a second high-temperature superfluid region appears, whose upper edge reaches $T_c\approx0.15\,E_F$. In the strict BCS (weak-coupling) mean-field description, the effective pair mass $M^*$ entering the quadratic pair dispersion of the non-condensed pairs becomes small, and the pair propagator loses its propagating $p^2$ dispersion in the weak-coupling limit \cite{Chen2005}. Because the superfluid stiffness scales as $n_s/M_B$, with $n_s$ the superfluid density and $M_B$ the pair mass, a small pair mass can still support a sizable stiffness and a relatively high $T_c$ \cite{Wu2025}. The same decrease enlarges the healing length and the vortex core, suppressing vortex proliferation. The resulting competition with thermal vortex unbinding is discussed in \cref{sec:bcsRes}. The flows and stiffness maps with $Z_m$ included are shown in \cref{fig:bcsKTphase}.


%
\end{document}